\documentclass[11pt]{article}
\usepackage[margin=1in]{geometry}
\usepackage{tikz}
\usepackage{amsmath,amssymb,booktabs}
\usepackage[hidelinks]{hyperref}
\newcommand{\ket}[1]{\lvert #1\rangle}
\newcommand{\bra}[1]{\langle #1\rvert}
\newcommand{\Z}{\mathbb Z}
\title{Quantum Signal Processing by\\ Nondemolition Measurements}
\author{Boaz Tamir\\{\small Faculty of Interdisciplinary Studies, Bar-Ilan University, Israel}}
\date{\today}
\begin{document}
\maketitle
\begin{abstract}
Can we identify the frequency of a quantum signal and still have the
signal available after the measurement? We describe a quantum
nondemolition measurement of discrete momentum using controlled
translations and a single reusable ancilla. On a ring of $2^n$ sites,
$n$ successive binary measurements identify an exact Fourier mode
and leave it unchanged up to a global phase. The procedure requires
neither a reference state nor access to the signal's preparation
unitary. For a superposition, one run selects one mode with its Born
probability. Applied to the exponent register in quantum order finding,
this readout reproduces Shor's Fourier sampling distribution. The order
must then be inferred from the samples. We derive the measurement from
a von Neumann coupling and relate it to iterative phase estimation.
For continuous signals we show how boundary conditions determine
whether a displacement measures mode parity or produces a periodic
spectral filter. We also examine how changing the readout of the same
coupling yields autocorrelations and circular convolutions. Measuring
the lag register gives complementary low-pass and high-pass filters
and implements a moving average directly on the signal amplitudes.
For a signal
with two Fourier modes on a ring, Prony's method recovers both frequencies
from the complex autocorrelations at shifts of one and two sites.
\end{abstract}

\section{Introduction}
Suppose a source delivers a quantum signal on a ring. We can translate
the signal, but we have no access to the circuit that prepared it.
What can we learn from one copy, and what state will be available for
the next experiment?

A half turn around the ring illustrates the principle. A Fourier mode with an
even number of oscillations around the ring returns unchanged. A mode
with an odd number acquires a minus sign. For a single mode, this sign
is an unobservable global phase. Now prepare a two-state
pointer in an equal superposition and translate the signal only on
the $\ket 1$ branch. The pointer ends in $(\ket 0+\ket 1)/\sqrt 2$ for
the even mode and $(\ket 0-\ket 1)/\sqrt 2$ for the odd mode. These
states are orthogonal. We can therefore read the parity of the mode
from the pointer while leaving either input mode intact.

This is the sense in which the measurement is \emph{nondemolition}.
It preserves each eigenstate of the observable being measured. For
a superposition of even and odd modes, the same pointer measurement
selects one parity and preserves the coherence among modes of that
parity. On a ring of $2^n$ sites, successive measurements with shorter
translations resolve all $n$ bits of the mode index. One run leaves
the signal in the selected Fourier mode. Repeating the readout on that
signal confirms the result. Estimating the original spectral weights
generally requires fresh copies.

The central idea of this paper is to use the same von Neumann
coupling~\cite{vonneumann} for several signal processing tasks by
changing what we measure and which register we keep. The coupling
lets a pointer control a translation of the signal. If we project
the signal onto a reference state, the pointer amplitudes record
how strongly the translated signal overlaps the reference at each
displacement. If we measure the pointer instead, the signal remains
available for further processing. For example, replacing the half
turn by a one-site shift makes the two pointer outcomes select half the
sum or half the difference of neighboring amplitudes. These are the
low-pass and high-pass filters studied below.

The connection between the eigenvalues of a cyclic shift and the
Fourier labels of its eigenstates goes back to Kitaev~\cite{kitaev}.
Our frequency readout applies the single-ancilla iterative phase
estimation procedure of Dob\v{s}\'i\v{c}ek et al.~\cite{iterative}
to this shift and uses classical feedback as in the semiclassical
Fourier measurement of Griffiths and Niu~\cite{griffiths}. 

Sections~\ref{sec:corr} and~\ref{sec:conv} develop the correlation
and convolution measurements starting from the quantum correlator
of Tamir, Cohen, and Masis~\cite{tamir}. Bera, Maitra, and
Tharrmashastha~\cite{bera} sample squared Boolean autocorrelations
by querying an oracle at inputs related by a bitwise XOR shift.
Here the apparatus translates the supplied signal cyclically.
When the reference projection is unavailable, a randomized SWAP test
on independent pairs of copies estimates the mean squared
autocorrelation. For uniformly sampled lags over the full ring, its reciprocal measures the effective number of
frequencies in the signal (Sec.~\ref{sec:precision}).

Section~\ref{sec:filters} constructs filters from coherent sums of
translations. As in classical signal processing, averaging neighboring
amplitudes suppresses rapid variations, while taking their difference
suppresses slowly varying components. Section~\ref{sec:unknown} develops the frequency readout
on discrete and continuous domains and compares it with Fourier
sampling in Shor's algorithm~\cite{shor,shorjournal}. Finally,
Sec.~\ref{sec:prony} returns to the question of what we can learn
from repeated preparations. For a two-mode signal, Prony's method
recovers both frequencies from exact complex autocorrelations at
two nonzero lags.

\section{Autocorrelation by controlled translation}
\label{sec:corr}
We start from the quantum correlator of Tamir, Cohen, and Masis~\cite{tamir},
Eqs.~(4)--(7). Let $\ket Q$ and $\ket{Q'}$ denote normalized signal and
reference states. A separate register stores the lag. Its observable is
$\hat A=\sum_{a\in W}a\ket a\bra a$, where $W$ is the set of allowed shifts.
The von Neumann interaction~\cite{vonneumann} couples this observable
to the momentum $\hat P$ of the signal through the Hamiltonian
$H_{\rm int}(t)=g(t)\hat A\otimes\hat P$. For a pulse with
$\int g(t)\,dt=1$, the interaction generates the unitary
$U_{\rm shift}=\exp(-i\hat A\otimes\hat P/\hbar)$.

Why does this interaction shift the signal? On the branch $\ket a$,
the observable $\hat A$ acts by multiplication by $a$. The signal
therefore evolves under $S_a=\exp(-ia\hat P/\hbar)$. For a continuous
coordinate $x$, this gives $(S_aQ)(x)=Q(x-a)$. Projecting onto the
reference then gives the amplitude $\int\overline{Q'(x)}Q(x-a)\,dx$.

On a ring of $N$ sites with unit spacing, use the discrete momentum
operator in Eq.~\eqref{eq:discrete-momentum} with $L=N$. As shown in
Sec.~\ref{sec:pointer}, its exponential translates a site by $a$
positions around the ring. Using the spectral decomposition of $\hat A$
and then linearity, we obtain
\begin{equation}
\begin{aligned}
 U_{\rm shift} &= \sum_{a\in W}\ket a\bra a\otimes
       \underbrace{e^{-ia\hat P/\hbar}}_{S_a},\\
 U_{\rm shift}(\ket a\otimes\ket j)
   &=\ket a\otimes\ket{j+a\bmod N},\\
 U_{\rm shift}\left(\frac{1}{\sqrt{|W|}}\sum_{a\in W}\ket a\otimes\ket Q\right)
   &=\frac{1}{\sqrt{|W|}}\sum_{a\in W}\ket a\otimes S_a\ket Q .
\end{aligned}
 \label{eq:controlled-shift}
\end{equation}
Thus the interaction itself generates all selected translations
coherently, before any register is measured. Implementing $U_{\rm shift}$ requires
a physical coupling or an equivalent circuit. Once $U_{\rm shift}$ has acted,
no additional shift is needed.

After projecting the signal onto $\ket{Q'}$, the unnormalized lag state is
\begin{equation}
 \ket{\widetilde L}=\frac{1}{\sqrt{|W|}}\sum_{a\in W}C(a)\ket a,
 \qquad C(a)=\bra{Q'}S_a\ket Q . \label{eq:correlation}
\end{equation}
Taking $\ket{Q'}=\ket Q$ gives the autocorrelation. Orthogonality of the
lag labels gives two distinct measurement statistics,
\begin{align}
 p_{\rm succ}&=\|\widetilde L\|^2
 =\frac{1}{|W|}\sum_{a\in W}|C(a)|^2, \label{eq:success}\\
 \Pr(a\mid{\rm success})&=
 \frac{|C(a)|^2}{\sum_{b\in W}|C(b)|^2}. \label{eq:lag}
\end{align}
One estimates Eq.~\eqref{eq:success} by counting successful projections in
all trials. To estimate Eq.~\eqref{eq:lag}, one reads the lag register on the
successful trials. If $V\ket 0=\ket{Q'}$, applying $V^\dagger$ and testing for
the all-zero outcome implements the projection. Both measurements use the lag
register in its original basis.

\paragraph{Access to the signal and to the reference.}
Suppose a source delivers $\ket Q$ on each trial and its preparation
unitary is unavailable. The experimenter chooses $W$ and prepares the lag
register independently. The coupling then produces every branch
$S_a\ket Q$ from the same incoming state in a single coherent interaction.
Measuring the lag register immediately after the coupling would give a
uniform outcome, since each translated state has unit norm. It is the
subsequent reference projection that weights the lag amplitudes by $C(a)$.
A detector implementing $\ket{Q'}\bra{Q'}$ suffices for this step regardless
of how the source prepared $\ket Q$.

\paragraph{A SWAP test at a fixed lag.}
For autocorrelation the reference is the incoming state itself, $Q'=Q$.
If we cannot implement the projection $\ket Q\bra Q$, we can still
measure the strength of the autocorrelation at a chosen lag $a$.
Ask the source for two independent copies of the same pure state and
translate only the second. Write $\ket{Q_a}=S_a\ket Q$, so that
$C(a)=\langle Q|Q_a\rangle$. Neither copy requires us to know the
preparation circuit.

In the SWAP test~\cite{swap}, initialize an ancilla in $\ket 0$, apply
a Hadamard, and exchange the two signal registers only on the $\ket 1$
branch. A second Hadamard on the ancilla gives
\begin{equation}
\begin{aligned}
 &\frac{1}{\sqrt 2}\bigl(\ket 0\ket Q\ket{Q_a}
                      +\ket 1\ket{Q_a}\ket Q\bigr)\\
 &\quad\xrightarrow{H\otimes I\otimes I}
 \frac{\ket 0}{2}\bigl(\ket Q\ket{Q_a}+\ket{Q_a}\ket Q\bigr)
 +\frac{\ket 1}{2}\bigl(\ket Q\ket{Q_a}-\ket{Q_a}\ket Q\bigr).
\end{aligned}
\label{eq:swap-state}
\end{equation}
The overlap of the two register orderings is
$\langle Q|Q_a\rangle\langle Q_a|Q\rangle=|C(a)|^2$.
Taking the squared norm of the $\ket 0$ branch gives
\begin{equation}
 p_0(a)=\frac{2+2|C(a)|^2}{4},
 \qquad |C(a)|^2=2p_0(a)-1 .
 \label{eq:swap-fixed}
\end{equation}
With $a$ held fixed, estimate $p_0(a)$ by the fraction of zeros over
fresh pairs. For example, identical states give zero on every trial,
while orthogonal states give zero half the time.

The SWAP test loses the phase of $C(a)$. If the complex autocorrelation
itself is needed, use a controlled translation on one supplied copy
per trial. Prepare $(\ket 0\ket Q+\ket 1 S_a\ket Q)/\sqrt 2$ and
measure the ancilla in the $X$ or $Y$ basis on separate trials. The
mean outcomes are $\operatorname{Re}C(a)$ and $\operatorname{Im}C(a)$,
respectively. For Eq.~\eqref{eq:success}, the squared magnitude in
Eq.~\eqref{eq:swap-fixed} already suffices.

\section{Circular convolution and the probability of postselection}
\label{sec:conv}
Suppose the lag register covers the entire ring, $W=\Z_N$. The same
apparatus can encode the circular convolution of two normalized signals.
To see how, expand the correlation in Eq.~\eqref{eq:correlation},
\begin{equation}
 C(a)=\sum_{x\in\Z_N}\overline{Q'(x)}\,Q(x-a).
 \label{eq:cross-correlation}
\end{equation}
Reflect the incoming signal before the controlled shift by applying
$R\ket x=\ket{-x\bmod N}$. The amplitude at site $x$ then becomes
$Q(a-x)$ after the shift. For a real kernel $Q'$, the original reference
projection suffices. For a complex kernel we assume access to a projection
onto $\ket{\overline{Q'}}$, whose amplitudes are $\overline{Q'(x)}$.
The resulting overlap is
\begin{equation}
 h(a)=\bra{\overline{Q'}}S_aR\ket Q
     =\sum_{x\in\Z_N}Q'(x)Q(a-x)=(Q'*Q)(a).
 \label{eq:circular-convolution}
\end{equation}
Thus the unnormalized lag state is
$\ket{\widetilde L_{\rm conv}}=N^{-1/2}\sum_a h(a)\ket a$.
On success, measuring the lag samples $|h(a)|^2/\|h\|_2^2$.

What determines how often this projection succeeds? With the unitary
Fourier convention
\begin{equation}
 \widehat Q(k)=\frac{1}{\sqrt N}\sum_{x\in\Z_N}Q(x)e^{-2\pi ikx/N},
 \label{eq:unitary-dft}
\end{equation}
the convolution theorem gives
\begin{equation}
 \widehat h(k)=\sqrt N\,\widehat{Q'}(k)\widehat Q(k).
 \label{eq:convolution-theorem}
\end{equation}
Since the Fourier transform preserves the squared norm (Parseval's
identity), Eq.~\eqref{eq:success} gives
\begin{equation}
 p_{\rm conv}
 =\frac{1}{N}\sum_{a\in\Z_N}|h(a)|^2
 =\frac{1}{N}\sum_{k\in\Z_N}|\widehat h(k)|^2
 =\sum_{k\in\Z_N}|\widehat{Q'}(k)|^2|\widehat Q(k)|^2 .
 \label{eq:conv-success}
\end{equation}
The success probability is the probability that independent draws from
the two normalized power spectra give the same frequency. For example,
if both spectra are uniform on the same $K$ frequencies, the probability
is $K(1/K)^2=1/K$. Disjoint spectra give zero.

\paragraph{Reading the spectral overlap with one ancilla.}
Let $\ket r=\ket{\overline{Q'}}$ and $P=\ket r\bra r$. For any incoming
signal $\ket\psi$, the component $P\ket\psi=\ket r\langle r|\psi\rangle$
lies along the reference, while $(I-P)\ket\psi$ is orthogonal to it.
We want the ancilla to record which of these two components is selected.
With the signal first and the ancilla second, the required unitary is
\begin{equation}
 U_{\rm ref}=(I-P)\otimes I+P\otimes X .
 \label{eq:reference-flip}
\end{equation}
The two projectors are orthogonal, so the cross terms in $U_{\rm ref}^\dagger U_{\rm ref}$
vanish. Since $X^\dagger X=I$, we obtain
$U_{\rm ref}^\dagger U_{\rm ref}=(I-P)^2\otimes I+P^2\otimes I=I\otimes I$.
Initializing the ancilla in $\ket 0$ gives
\begin{equation}
\begin{aligned}
 U_{\rm ref}(\ket\psi\otimes\ket 0)
 &= (I-P)\ket\psi\otimes I\ket 0+P\ket\psi\otimes X\ket 0\\
 &= (I-P)\ket\psi\otimes\ket 0+P\ket\psi\otimes\ket 1\\
 &= \bigl(\ket\psi-\alpha\ket r\bigr)\otimes\ket 0
     +\alpha\ket r\otimes\ket 1,
 \qquad \alpha=\langle r|\psi\rangle .
\end{aligned}
 \label{eq:reference-action}
\end{equation}
Thus the probability of reading $1$ is $|\alpha|^2$. If the signal
already lies in either eigenspace of $P$, the measurement leaves it
unchanged. For a superposition, the outcome selects one component.

\paragraph{Building the circuit from the reference alone.}
The only state preparation circuit we need to know is the one for $Q'$.
The incoming signal $Q$ may be supplied by an unknown source.
Suppose a known unitary circuit $W$ prepares $\ket{Q'}$ from $\ket{0^n}$.
For a real reference take $V=W$. For a complex reference, conjugate
each gate of $W$ in the computational basis, keeping the gate order.
Then $V=\overline W$ prepares $\ket{\overline{Q'}}$. In either case,
\begin{equation}
 V\ket{0^n}=\ket r,\qquad
 \Pi_0=\ket{0^n}\bra{0^n},\qquad V\Pi_0V^\dagger=P .
 \label{eq:reference-prepare}
\end{equation}
First apply $V^\dagger$ to the signal. The amplitude of $\ket{0^n}$
is now $\bra{0^n}V^\dagger\ket\psi=\langle r|\psi\rangle$.
Next flip the ancilla only when all signal qubits are zero. This is a
controlled $X$ conditioned on the all-zero string, implemented by applying $X$ to each
signal qubit before and after an ordinary multi-controlled $X$.
Finally apply $V$ to return to the original basis. Writing the gates in operator order, with the first gate
on the right, gives
\begin{equation}
\begin{aligned}
 &(V\otimes I)\bigl[(I-\Pi_0)\otimes I+\Pi_0\otimes X\bigr]
 (V^\dagger\otimes I)\\
 &\qquad=(I-V\Pi_0V^\dagger)\otimes I+
 (V\Pi_0V^\dagger)\otimes X=U_{\rm ref} .
\end{aligned}
 \label{eq:reference-circuit}
\end{equation}
For example, if $\ket r=\ket+$, then $V=V^\dagger=H$.
The first Hadamard maps $\alpha\ket++\beta\ket-$ to
$\alpha\ket 0+\beta\ket 1$. The zero-controlled flip marks the
$\ket 0$ term, and the second Hadamard gives
$\alpha\ket+\ket 1+\beta\ket-\ket 0$.

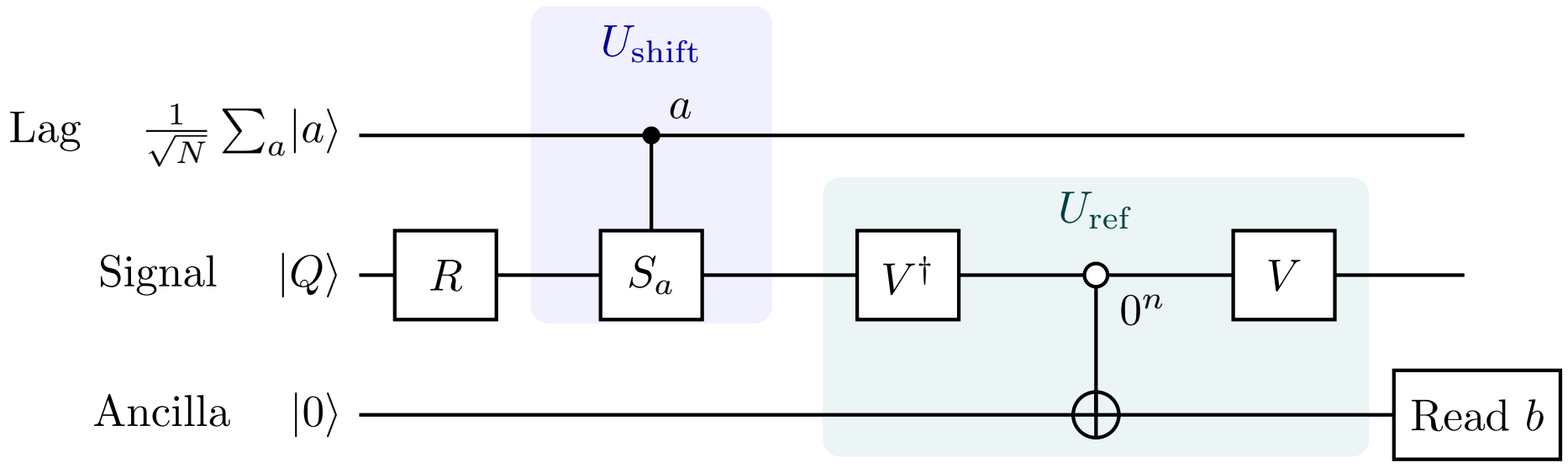
\begin{figure}[!htbp]
\centering
\begin{tikzpicture}[x=1cm,y=1cm,font=\small,
 gate/.style={draw,thick,fill=white,minimum width=8mm,minimum height=7mm},
 lab/.style={anchor=east}]
\fill[blue!6,rounded corners] (1.35,-1.48) rectangle (3.25,1.02);
\fill[teal!8,rounded corners] (3.65,-2.53) rectangle (7.95,-.33);
\node[blue!60!black] at (2.3,.72) {$U_{\rm shift}$};
\node[teal!50!black] at (5.8,-.59) {$U_{\rm ref}$};
\node[lab] at (0,0) {Lag \quad $\frac{1}{\sqrt N}\sum_a\ket a$};
\node[lab] at (0,-1.1) {Signal \quad $\ket Q$};
\node[lab] at (0,-2.2) {Ancilla \quad $\ket 0$};
\foreach \y in {0,-1.1,-2.2} \draw[thick] (0,\y)--(8.7,\y);
\node[gate] at (.68,-1.1) {$R$};
\draw[thick] (2.3,0)--(2.3,-1.1);
\fill (2.3,0) circle (2pt);
\node[above right] at (2.3,0) {$a$};
\node[gate] at (2.3,-1.1) {$S_a$};
\node[gate] at (4.32,-1.1) {$V^\dagger$};
\node[gate] at (7.28,-1.1) {$V$};
\draw[thick] (5.8,-1.1)--(5.8,-2.2);
\draw[thick,fill=white] (5.8,-1.1) circle (2.6pt);
\node[below right] at (5.85,-1.12) {$0^n$};
\draw[thick] (5.8,-2.2) circle (.18) (5.8,-2.38)--(5.8,-2.02);
\node[gate] at (8.8,-2.2) {Read $b$};
\end{tikzpicture}
\caption{Three-register circuit for circular convolution. After reflection
by $R$, $U_{\rm shift}$ acts on the lag and signal registers, and
$U_{\rm ref}$ acts on the signal and ancilla. The open control flips
the ancilla when every signal qubit is zero. Outcome $b=1$ selects
the component in Eq.~\eqref{eq:reference-lags}.}
\label{fig:convolution}
\end{figure}

\paragraph{The three-register convolution circuit.}
Figure~\ref{fig:convolution} combines the controlled translation $U_{\rm shift}$ of
Eq.~\eqref{eq:controlled-shift} with the reference test $U_{\rm ref}$
of Eq.~\eqref{eq:reference-circuit}. Throughout the calculation the
registers appear in the order lag, signal, ancilla. Read the circuit
from left to right. Each of the first two wires represents a register.

First reflect the signal with $R$, then shift it by the value in the
lag register. The ancilla remains in $\ket 0$ during these operations.
Writing all sums over $a\in\Z_N$, we have
\begin{equation}
\begin{aligned}
 \ket{\Psi_0}&=\frac1{\sqrt N}\sum_a\ket a\otimes\ket Q\otimes\ket 0,\\
 \ket{\Psi_1}&=(I\otimes R\otimes I)\ket{\Psi_0}
 =\frac1{\sqrt N}\sum_a\ket a\otimes R\ket Q\otimes\ket 0,\\
 \ket{\Psi_2}&=(U_{\rm shift}\otimes I)\ket{\Psi_1}
 =\frac1{\sqrt N}\sum_a\ket a\otimes S_aR\ket Q\otimes\ket 0 .
\end{aligned}
\label{eq:conv-three-inputs}
\end{equation}
Next apply $U_{\rm ref}$ to the signal and ancilla, leaving the lag
register untouched. Substituting $\ket\psi=S_aR\ket Q$ into
Eq.~\eqref{eq:reference-action} on each branch gives the full state
before the ancilla is read,
\begin{equation}
\begin{aligned}
 \ket{\Psi_3}&=(I\otimes U_{\rm ref})\ket{\Psi_2}\\
 &=\frac1{\sqrt N}\sum_a\ket a\otimes (I-P)S_aR\ket Q\otimes\ket 0\\
 &\quad+\frac1{\sqrt N}\sum_a\ket a\otimes PS_aR\ket Q\otimes\ket 1 .
\end{aligned}
\label{eq:conv-three-output}
\end{equation}
In the second term the projector extracts the overlap defined in
Eq.~\eqref{eq:circular-convolution}. Since $\ket r=\ket{\overline{Q'}}$,
we have $PS_aR\ket Q=\ket r\bra r S_aR\ket Q=h(a)\ket r$.
Thus the unnormalized component for outcome $b=1$ is
\begin{equation}
 \frac{1}{\sqrt N}\sum_{a\in\Z_N}h(a)\ket a\otimes\ket r\otimes\ket 1 .
 \label{eq:reference-lags}
\end{equation}
The lag states are orthogonal. Taking the squared norm and using
Eq.~\eqref{eq:conv-success} therefore gives
\begin{equation}
 \Pr(\text{ancilla}=1)=p_{\rm conv}
 =\sum_{k\in\Z_N}|\widehat Q(k)|^2\,|\widehat{Q'}(k)|^2 .
 \label{eq:spectral-ancilla}
\end{equation}
The fraction of trials yielding $1$ thus estimates the overlap of the
two power spectra without a Fourier transform. On each such trial the
lag register retains the normalized convolution state
$\sum_{a\in\Z_N}h(a)\ket a/\|h\|_2$ for further processing.

\paragraph{Averaging the SWAP test over random lags.}
Return to autocorrelation, with $Q'=Q$ and no reflection $R$.
To estimate the average in Eq.~\eqref{eq:success}, we need only change
how we choose the lag. Each trial has two sources of randomness.
First draw a lag $A$ uniformly from $W$. Given $A=a$, translate the
second of two fresh copies by $a$ and perform one SWAP test. Let
$B\in\{0,1\}$ be the ancilla outcome and define the score $Z=(-1)^B$.
The same scoring rule applies to every lag, but the probability of
each outcome depends on the lag.

For the \emph{inner expectation}, hold the lag fixed at $a$ and average
over the two possible ancilla outcomes. By Eq.~\eqref{eq:swap-fixed},
\begin{equation}
 \mathbb E[Z\mid A=a]
 =(+1)p_0(a)+(-1)[1-p_0(a)]
 =2p_0(a)-1=|C(a)|^2 .
 \label{eq:swap-conditional}
\end{equation}
For the \emph{outer expectation}, average these conditional means over
the random lag. The law of total expectation gives
\begin{equation}
 \mathbb E[Z]
 =\mathbb E_A\!\left[\mathbb E[Z\mid A]\right]
 =\frac{1}{|W|}\sum_{a\in W}\mathbb E[Z\mid A=a]
 =\frac{1}{|W|}\sum_{a\in W}|C(a)|^2=p_{\rm succ}.
 \label{eq:swap-average}
\end{equation}
The two averages describe a single experiment. We draw a lag afresh
on each trial, allowing repetitions, and pool the scores. We need
neither a separate estimate at each lag nor a visit to every lag.
This procedure estimates the success
probability of the reference projection. Preparing the coherent lag
state in Eq.~\eqref{eq:correlation} still requires that projection.

To see what the average measures on the full ring, write
$\ket Q=\sum_k\widehat Q(k)\ket{\omega_k}$, where
$\langle x|\omega_k\rangle=e^{2\pi ikx/N}/\sqrt N$. Since
$S_a\ket{\omega_k}=e^{-2\pi ika/N}\ket{\omega_k}$, orthogonality gives
\begin{equation}
 C(a)=\bra Q S_a\ket Q
 =\sum_{k\in\Z_N}|\widehat Q(k)|^2 e^{-2\pi ika/N},
 \qquad \widehat C(k)=\sqrt N\,|\widehat Q(-k)|^2 .
 \label{eq:swap-spectrum}
\end{equation}
For $W=\Z_N$, Parseval's identity now yields
\begin{equation}
 p_{\rm succ}=\mathbb E[Z]
 =\frac1N\sum_{a\in\Z_N}|C(a)|^2
 =\frac1N\sum_{k\in\Z_N}|\widehat C(k)|^2
 =\sum_{k\in\Z_N}|\widehat Q(k)|^4 .
 \label{eq:autocorrelation-power}
\end{equation}

\paragraph{Remark on the participation ratio.}
Two identical copies have the same frequency distribution, but independent
measurements can give different outcomes. If $p_k=|\widehat Q(k)|^2$,
the probability that both measurements give a particular $k$ is
$p_k^2=|\widehat Q(k)|^4$. Summing over $k$ gives the probability of
agreement, or \emph{collision probability}, in Eq.~\eqref{eq:autocorrelation-power}.
Its reciprocal is the \emph{participation ratio} in the Fourier basis,
\begin{equation}
 K_{\rm eff}=\frac{1}{p_{\rm succ}}
 =\frac{1}{\sum_{k\in\Z_N}|\widehat Q(k)|^4}
 =\left(\frac{1}{N}\sum_{a\in\Z_N}|C(a)|^2\right)^{-1}.
 \label{eq:participation-ratio}
\end{equation}
If $K$ frequencies share the power equally, then
$p_{\rm succ}=K(1/K)^2=1/K$ and $K_{\rm eff}=K$.
For unequal powers, $K_{\rm eff}$ measures the effective number of
frequencies. For example, two frequencies with powers $3/4$ and $1/4$
give $K_{\rm eff}=1/[(3/4)^2+(1/4)^2]=1.6$.

The translation picture explains why this quantity measures spectral
concentration. A translation changes a single Fourier mode only by a
global phase, so $|C(a)|=1$ at every lag. With several modes, their
relative phases change with the lag and their contributions to $C(a)$
can cancel. The random-lag SWAP test thus lets us estimate the effective
number of frequencies without a Fourier transform or a preparation
circuit for $Q$.

\subsection{Sampling complexity of the participation ratio}
\label{sec:precision}
How many copies are needed to estimate $K_{\rm eff}$ in
Eq.~\eqref{eq:participation-ratio}? Take $W=\Z_N$ and perform $T$
independent trials as in Eq.~\eqref{eq:swap-average}. If $n_0$ trials
give ancilla outcome zero, the sum of the scores is $n_0-(T-n_0)$.
The sample mean therefore estimates the collision probability as
\begin{equation}
 \bar Z=\frac1T\sum_{i=1}^T Z_i=\frac{2n_0}{T}-1,
 \qquad \mathbb E[\bar Z]=p_{\rm succ}.
 \label{eq:swap-mean}
\end{equation}
Both possible scores have square one. Thus $\mathbb E[Z^2]=1$, and
independence of the trials gives
\begin{equation}
 \operatorname{Var}(\bar Z)
 =\frac{\mathbb E[Z^2]-\mathbb E[Z]^2}{T}
 =\frac{1-p_{\rm succ}^2}{T},
 \qquad
 \frac{\sqrt{\operatorname{Var}(\bar Z)}}{p_{\rm succ}}
 =\sqrt{\frac{K_{\rm eff}^2-1}{T}} .
 \label{eq:swap-precision}
\end{equation}
For example, if ten frequencies share the power equally, then
$p_{\rm succ}=0.1$. The ancilla gives zero with probability $0.55$
and one with probability $0.45$. A relative standard error of $10\%$
in the estimated collision probability requires
$T=(10^2-1)/0.1^2=9{,}900$ trials, or $19{,}800$ fresh copies.
When $\bar Z$ is positive we can estimate $K_{\rm eff}$ by $1/\bar Z$,
but near zero the reciprocal can greatly magnify sampling errors.
The single-copy measurement in Sec.~\ref{sec:unknown} instead selects
one frequency from the signal.

\subsection{Comparing frequency windows by quantum measurements}
\label{sec:windows}
A small probability of observing $\ket 1$ can have two explanations.
The signals may share few frequencies, or they may spread their power
over the same broad band. To distinguish these cases, write
$P_Q(k)=|\widehat Q(k)|^2$ and let $p(Q,Q')$ denote the probability
in Eq.~\eqref{eq:conv-success}.

Suppose $Q$ and $Q'$ have uniform power on nonempty frequency windows
$B_1$ and $B_2$, respectively, and zero power elsewhere. Each common
frequency contributes $1/(|B_1||B_2|)$ to the probability. Thus
\begin{equation}
 p(Q,Q')=\frac{|B_1\cap B_2|}{|B_1|\,|B_2|}.
 \label{eq:window-overlap}
\end{equation}
Even two identical windows of width ten give a probability of only
$0.10$. We can account for this dependence on bandwidth by measuring
each signal against itself.

For arbitrary normalized signals, define the spectral similarity
\begin{equation}
 \mathcal S(Q,Q')=
 \frac{p(Q,Q')}{\sqrt{p(Q,Q)\,p(Q',Q')}}
 =\frac{\sum_k P_Q(k)P_{Q'}(k)}
 {\sqrt{\sum_k P_Q(k)^2}\,\sqrt{\sum_k P_{Q'}(k)^2}} .
 \label{eq:spectral-similarity}
\end{equation}
This is the cosine similarity of the power spectra. Nonnegativity and
the Cauchy--Schwarz inequality give $0\le\mathcal S\le1$. Equality
at one requires proportional spectra, which must coincide since each
sums to one. Equality at zero means that the frequency supports are
disjoint. Signals with identical power spectra can still differ in phase.

For uniform windows, $\mathcal S=|B_1\cap B_2|/\sqrt{|B_1||B_2|}$.
When the widths agree, this is the fraction of either window shared
by both signals.

\noindent\begin{minipage}{\linewidth}
For two windows of width ten we obtain
\begin{center}
\begin{tabular}{lccccc}
\toprule
Common frequencies & 10 & 8 & 5 & 2 & 0\\
\midrule
$p(Q,Q')$ & 0.10 & 0.08 & 0.05 & 0.02 & 0\\
$\mathcal S(Q,Q')$ & 1.00 & 0.80 & 0.50 & 0.20 & 0\\
\bottomrule
\end{tabular}
\end{center}\end{minipage}

The same random-lag SWAP test also works when both signals are unknown.
Compare $\ket{Q'}$ with $S_a\ket Q$ for a uniformly random $a\in\Z_N$.
By Eq.~\eqref{eq:cross-correlation} and Parseval's identity, the mean
score is $N^{-1}\sum_a|\bra{Q'}S_a\ket Q|^2=p(Q,Q')$. Repeat with
pairs from each source separately to estimate $p(Q,Q)$ and $p(Q',Q')$.
Use these three mean scores in Eq.~\eqref{eq:spectral-similarity}.
Small overlaps can require many trials. If either estimated
self-overlap is nonpositive, further trials are needed before forming the ratio.

\section{Quantum low-pass and high-pass filters by von~Neumann~measurements}
\label{sec:filters}
Can we suppress rapid variations in an unknown signal and keep the
filtered state for further processing? In Sec.~\ref{sec:conv} we
projected the signal onto a reference and kept the lag register.
Here we reverse these roles. We measure the lag register and keep
the signal. The interaction $U_{\rm shift}$ in
Eq.~\eqref{eq:controlled-shift} stays the same.

\subsection{Adding and subtracting neighboring amplitudes}
Consider a ring of $N$ sites with unit spacing. Prepare the pointer in
$\ket+=(\ket0+\ket1)/\sqrt2$, so its two branches correspond to
no shift and a shift by one site. After the interaction, apply a
Hadamard to the pointer. The joint state evolves as
\begin{equation}
\begin{aligned}
 \ket+\ket Q
 &\ \xrightarrow{U_{\rm shift}}\
 \frac{\ket0\ket Q+\ket1 S_1\ket Q}{\sqrt2}\\
 &\ \xrightarrow{H\otimes I}\
 \ket0\,\underbrace{\frac{I+S_1}{2}}_{M_0}\ket Q
 +\ket1\,\underbrace{\frac{I-S_1}{2}}_{M_1}\ket Q .
\end{aligned}
\label{eq:filter-pair}
\end{equation}
Reading the pointer gives one of two unnormalized signals,
\begin{equation}
 (M_0 Q)(x)=\frac{Q(x)+Q(x-1)}{2},\qquad
 (M_1 Q)(x)=\frac{Q(x)-Q(x-1)}{2}.
 \label{eq:filter-neighbors}
\end{equation}
The sum reinforces neighboring amplitudes with similar phases.
The difference cancels a constant signal. For an even ring, consider
the alternating signal $Q(x)=(-1)^x/\sqrt N$. Its neighbors cancel
in the sum and reinforce in the difference, so the pointer gives
$1$ with certainty. A constant signal gives $0$ with certainty.

To quantify this effect, write $q=2\pi k/N$ modulo $2\pi$, represented
in $[-\pi,\pi)$. Since $S_1\ket{\omega_k}=e^{-iq}\ket{\omega_k}$, the
probabilities of the two outcomes for a single mode are
\begin{equation}
 T_0(q)=\left|\frac{1+e^{-iq}}2\right|^2=\cos^2(q/2),\qquad
 T_1(q)=\left|\frac{1-e^{-iq}}2\right|^2=\sin^2(q/2).
 \label{eq:filter-power}
\end{equation}
Thus outcome $0$ selects the low-pass filter and outcome $1$ the
high-pass filter. Their power responses sum to one. A single run
produces one of the two outputs. For a shift by $d$ sites, replace
$q$ by $dq$. Larger integer shifts can create additional passbands
within the principal frequency interval.

\subsection{A moving average from several translations}
Choose $M$ consecutive lags, $1\le M\le N$, and prepare the apparatus
in $\ket{A_M}=M^{-1/2}\sum_{a=0}^{M-1}\ket a$. After the coupling,
project the apparatus back onto $\ket{A_M}$. This can be done by
undoing its preparation and testing for the all-zero outcome. Each
lag contributes one factor $1/\sqrt M$ from preparation and another
from projection. The resulting signal is
\begin{equation}
\begin{aligned}
 F_M\ket Q
 &= (\bra{A_M}\otimes I)U_{\rm shift}(\ket{A_M}\otimes\ket Q)\\
 &=\frac1M\sum_{a=0}^{M-1}S_a\ket Q,\qquad
 (F_M Q)(x)=\frac1M\sum_{a=0}^{M-1}Q(x-a).
\end{aligned}
\label{eq:filter-moving}
\end{equation}
The amplitudes of the shifted signals add coherently. Reading the
individual lag $a$ would instead leave just one translated signal.

\paragraph{Frequency response of the moving average.}
We define $H_M(q)$ as the \emph{complex frequency response} of the
$M$-point moving average $F_M$. It is the factor by which the filter
multiplies the Fourier amplitude at wave number $q=2\pi k/N$ before
normalization. Thus the input coefficient $\widehat Q(k)$ becomes
$H_M(q)\widehat Q(k)$. The magnitude $|H_M(q)|$ gives the amplitude
gain, and the argument of $H_M(q)$ gives the phase shift wherever the
response is nonzero. The power response $|H_M(q)|^2$ is the probability
of successful postselection for an input consisting of that mode alone.

Each translation contributes a phase factor $e^{-iqa}$ because
$S_a\ket{\omega_k}=e^{-iqa}\ket{\omega_k}$. Averaging these factors
in Eq.~\eqref{eq:filter-moving} and summing the geometric series gives
\begin{equation}
 F_M\ket{\omega_k}=H_M(q)\ket{\omega_k},\qquad
 H_M(q)=\frac1M\sum_{a=0}^{M-1}e^{-iqa}
 =e^{-iq(M-1)/2}\frac{\sin(Mq/2)}{M\sin(q/2)} .
 \label{eq:filter-geometric}
\end{equation}
At $q=0$ the sum gives $H_M(0)=1$. For $M\ge2$ the first positive
zero of the response curve lies at $2\pi/M$. Increasing $M$ narrows
the central band, but sidelobes can transmit some higher frequencies.
The ring samples the curve only at its allowed wave numbers.

\subsection{Repeated filtering with one reusable pointer}
\begin{figure}[!htb]
\centering
\begin{tikzpicture}[x=5.4cm,y=3.15cm,font=\small]
\definecolor{lowblue}{RGB}{24,80,145}
\definecolor{highred}{RGB}{176,65,28}
\foreach \y/\lab in {0/0,.25/0.25,.5/0.50,.75/0.75,1/1}{
 \draw[black!15] (-1,\y)--(1,\y);
 \node[left] at (-1,\y) {\lab};}
\foreach \x/\lab in {-1/{-\pi},-.5/{-\pi/2},0/0,.5/{\pi/2},1/{\pi}}{
 \draw[black!15] (\x,0)--(\x,1);
 \node[below] at (\x,0) {$\lab$};}
\draw[black!65] (-1,1)--(-1,0)--(1,0);
\node[rotate=90] at (-1.25,.5) {Power transmission};
\node at (0,-.26) {Wave number $q$};
\draw[lowblue,very thick] plot[domain=-1:1,samples=201]
 (\x,{((1+2*cos(180*\x)+2*cos(360*\x))/5)^2});
\draw[highred,very thick,dashed] plot[domain=-1:1,samples=201]
 (\x,{cos(90*\x)^8});
\draw[lowblue,very thick] (-.96,.89)--(-.8,.89);
\node[right,lowblue] at (-.8,.89) {$|H_5(q)|^2$};
\draw[highred,very thick,dashed] (.46,.89)--(.62,.89);
\node[right,highred] at (.62,.89) {$\cos^8(q/2)$};
\end{tikzpicture}
\caption{Two filters using shifts $0$ through $4$. The uniform moving
average (solid) has a narrower central band and small sidelobes.
Four successive low-pass outcomes (dashed) give binomial weights
and suppress the alternating mode completely.}
\label{fig:filter}
\end{figure}
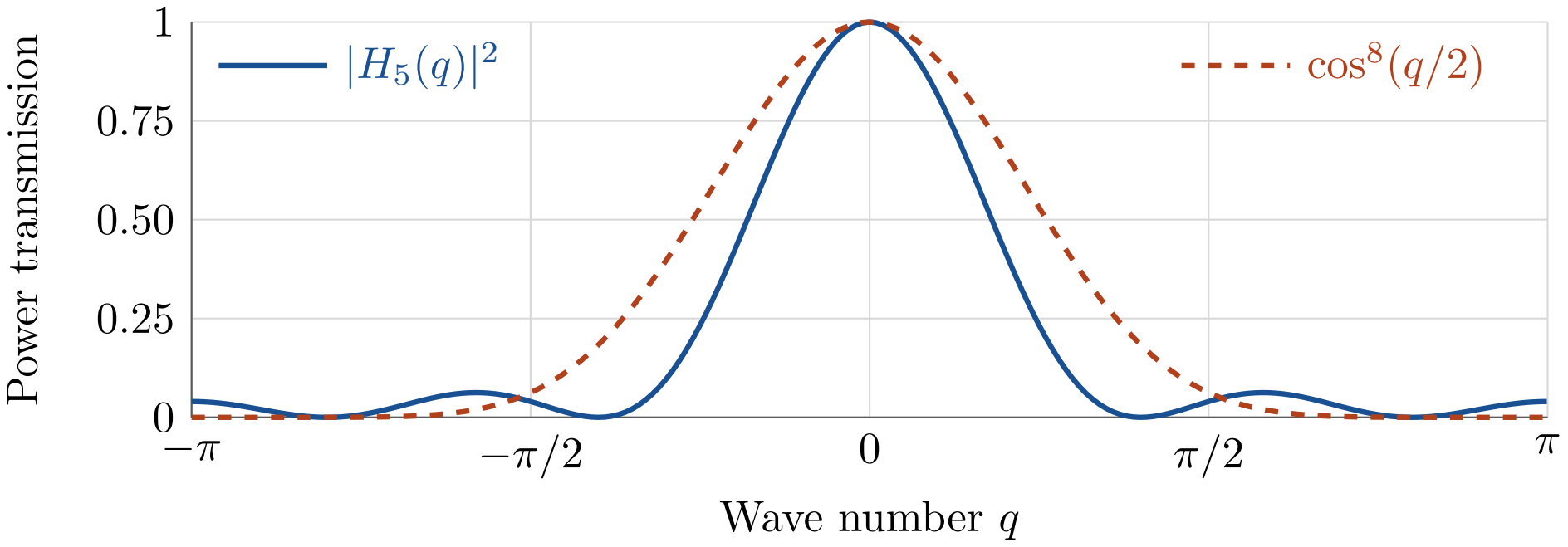

Another way to add several shifts is to repeat the one-site test,
resetting the pointer and retaining outcome $0$ at every round.
After $m$ successes, the binomial theorem gives
\begin{equation}
 M_0^m=2^{-m}\sum_{a=0}^{m}\binom ma S_a,\qquad
 T_{0,m}(q)=\cos^{2m}(q/2).
 \label{eq:filter-binomial}
\end{equation}
For example, two successful rounds give weights $(1,2,1)/4$ on
three consecutive sites. These weights produce a response that
decreases monotonically with $|q|$ up to $\pi$. Figure~\ref{fig:filter}
compares the two weighting rules for the same five shifts.

\paragraph{What remains after a successful measurement?}
Let $F$ be the operator for the desired outcome or sequence of outcomes,
with $F\ket{\omega_k}=H(q_k)\ket{\omega_k}$. Here $q_k=2\pi k/N$ modulo $2\pi$. For a normalized input
$\ket Q=\sum_k\widehat Q(k)\ket{\omega_k}$, the probability of obtaining
that output and the corresponding normalized state are
\begin{equation}
 p_F=\|F\ket Q\|^2=\sum_k|\widehat Q(k)|^2|H(q_k)|^2,\qquad
 \ket{Q_F}=\frac{F\ket Q}{\sqrt{p_F}}\quad(p_F>0).
 \label{eq:filter-success}
\end{equation}
For example, let $N$ be even and give the constant and alternating
modes equal amplitudes. A single low-pass outcome then gives
\begin{equation}
 M_0\frac{\ket{\omega_0}+\ket{\omega_{N/2}}}{\sqrt2}
 =\frac{\ket{\omega_0}}{\sqrt2},\qquad
 p_F=\frac12,\qquad \ket{Q_F}=\ket{\omega_0}.
 \label{eq:filter-example}
\end{equation}
The pointer records which filter acted. The signal remains available
for further processing without a Fourier transform or access to its
preparation circuit. A successful filter preserves a single Fourier
mode up to a phase, while it generally changes the relative weights
of a superposition. If the desired outcome fails, another attempt
on the original input generally requires a fresh copy.

\section{Frequency identification of an unknown quantum signal by successive von Neumann measurements}
\label{sec:unknown}
Suppose a source delivers a single state $\ket Q$ on a ring of
$L=2^n$ sites. We know the coordinate basis and can control cyclic
translations $S_d\ket a=\ket{a+d\bmod L}$. We have no description of
the amplitudes, no access to the preparation unitary and no reference
projector. What frequency information can we obtain from this one copy?

\subsection{Coupling a two-state pointer to the signal}
\label{sec:pointer}
Following Kitaev's observation that the Fourier label can be measured
through the eigenvalue of a cyclic permutation~\cite{kitaev}, write
\begin{equation}
 \ket Q=\sum_{k=0}^{L-1}c_k\ket{\omega_k},\qquad
 c_k=\langle\omega_k|Q\rangle=\widehat Q(k).
 \label{eq:mode-expansion}
\end{equation}
This expansion describes the state for the analysis. The experiment
requires no prior calculation of the $c_k$.
The Fourier modes diagonalize the cyclic shift,
\begin{equation}
 \ket{\omega_k}=\frac{1}{\sqrt L}\sum_{a=0}^{L-1}e^{2\pi i ka/L}\ket a,
 \qquad S_d\ket{\omega_k}=e^{-2\pi i kd/L}\ket{\omega_k}.
 \label{eq:shift-eigenvalue}
\end{equation}

With unit lattice spacing, choose the discrete momentum operator
\begin{equation}
 \hat P=\frac{2\pi\hbar}{L}\sum_{k=0}^{L-1} k\ket{\omega_k}\bra{\omega_k}.
 \label{eq:discrete-momentum}
\end{equation}
On each Fourier mode, $\exp(-id\hat P/\hbar)$ has eigenvalue
$e^{-2\pi i kd/L}$. Since the modes form a complete basis, this proves
$e^{-id\hat P/\hbar}=S_d$ for every integer displacement $d$.

\paragraph{Remark on implementation.}
The digital circuit only needs to implement the joint unitary $U_d$.
There is no need to construct the matrix of $\hat P$ or to engineer
the interaction Hamiltonian $H_{\rm int}(t)$ itself. As we show below,
controlled modular addition implements $U_d$ directly. The von Neumann
Hamiltonian specifies one way of generating this unitary. The physical
gates in Fig.~\ref{fig:shift-circuit} may have different generators.

\paragraph{From the interaction to the controlled translation.}
Use one ancilla as the pointer. In the ordered basis
$(\ket0,\ket1)$ its displacement observable is
\begin{equation}
 \hat A_d=d\ket1\bra1=
 \begin{pmatrix}0&0\\0&d\end{pmatrix}.
 \label{eq:pointer-matrix}
\end{equation}
Taking the pointer as the first tensor factor gives
\begin{equation}
 \hat A_d\otimes\hat P=
 \begin{pmatrix}0_L&0_L\\0_L&d\hat P\end{pmatrix},
 \label{eq:interaction-blocks}
\end{equation}
where $0_L$ denotes the $L\times L$ zero matrix. The upper and lower
blocks correspond to pointer states $\ket0$ and $\ket1$, respectively.
For a pulse of duration $T$, take
\begin{equation}
 H_{\rm int}(t)=g(t)\hat A_d\otimes\hat P,\qquad
 \int_0^T g(t)\,dt=1 .
 \label{eq:pointer-pulse}
\end{equation}
The Hamiltonians at different times commute because they are scalar
multiples of the same operator. We can therefore integrate the pulse
and exponentiate the two diagonal blocks separately. In particular,
the zero block exponentiates to the identity $I_L$. Thus
\begin{equation}
\begin{aligned}
 U_d
 &=\exp\!\left[-\frac{i}{\hbar}\int_0^T H_{\rm int}(t)\,dt\right]
 =\exp\!\left[-\frac{i}{\hbar}\hat A_d\otimes\hat P\right]\\[3pt]
 &=\exp\!\left[-\frac{i}{\hbar}
   \begin{pmatrix}0_L&0_L\\0_L&d\hat P\end{pmatrix}\right]
 =\begin{pmatrix}I_L&0_L\\0_L&e^{-id\hat P/\hbar}\end{pmatrix}\\[3pt]
 &=\begin{pmatrix}I_L&0_L\\0_L&S_d\end{pmatrix}
 =\ket0\bra0\otimes I_L+\ket1\bra1\otimes S_d .
\end{aligned}
 \label{eq:controlled-unitary}
\end{equation}
For a pointer bit $b\in\{0,1\}$ this is exactly the arithmetic operation
$U_d\ket b\ket a=\ket b\ket{a+bd\bmod L}$. The upper block leaves the
signal unchanged and the lower block translates it by $d$ sites.

\paragraph{Phase kickback.}
Preparing $\ket{+}=(\ket0+\ket1)/\sqrt2$ gives, by linearity,
\begin{equation}
 U_d\ket{+}\ket Q
 =\frac{\ket0\ket Q+\ket1 S_d\ket Q}{\sqrt2}.
 \label{eq:pointer-branches}
\end{equation}
For a single Fourier mode we can factor out the signal state,
\begin{equation}
\begin{aligned}
 U_d\ket{+}\ket{\omega_k}
 &=\frac{\ket0\ket{\omega_k}+
 e^{-2\pi i kd/L}\ket1\ket{\omega_k}}{\sqrt2}\\
 &=\frac{\ket0+e^{-2\pi i kd/L}\ket1}{\sqrt2}\otimes\ket{\omega_k}.
\end{aligned}
 \label{eq:phase-kickback}
\end{equation}
The translation phase becomes a relative phase of the pointer. We
can read it by interfering the two pointer branches, leaving the
signal in the same mode. This is why the reference projection used
for convolution is unnecessary here.

\subsection{Reading one frequency bit at a time}
\label{sec:bits}
Set $d=L/2$ in the von Neumann interaction of Sec.~\ref{sec:pointer}.
On the $\ket 1$ branch of the ancilla, the interaction itself generates
the half-ring translation $S_{L/2}=\exp[-i(L/2)\hat P/\hbar]$. On the
$\ket 0$ branch the signal stays in place. Prepare the ancilla in
$\ket 0$ and apply a Hadamard to it, followed by $U_{L/2}$ and a second
Hadamard on the ancilla. For any signal state $\ket Q$ the result is
\begin{equation}
 \ket 0\,\frac{I+S_{L/2}}{2}\ket Q+
 \ket 1\,\frac{I-S_{L/2}}{2}\ket Q .
 \label{eq:parity-branches}
\end{equation}
Since the phase of a half shift is $(-1)^k$, the two branches retain
the even and odd frequencies, respectively. Measuring the ancilla gives
the least significant bit $b_0$. Both outcomes are useful.

For the next bit, reset the ancilla and use a shift of $L/4$. If $b_0=0$,
the possible phases are $1$ and $-1$. If $b_0=1$, they are $-i$ and $i$.
In the latter case applying $\operatorname{diag}(1,i)$ to the ancilla
before its final Hadamard converts these phases to $1$ and $-1$.
The measurement now distinguishes the two remaining classes modulo four.

\begin{figure}[htbp]
\centering
\begin{tikzpicture}[x=.01\linewidth,y=-.01\linewidth,
 font=\small,wire/.style={draw=navy,line width=.7pt},
 gate/.style={rounded corners=1.5pt,fill=#1,text=white,
 minimum size=16pt,inner sep=2pt},dot/.style={circle,fill=#1,inner sep=2pt}]
\definecolor{navy}{HTML}{172D45}
\definecolor{first}{HTML}{175BA4}
\definecolor{second}{HTML}{006E68}
\definecolor{feedback}{HTML}{AA4911}
\draw[first,thick] (14,0)--(44,0);
\draw[second,thick] (46,0)--(99,0);
\node[first,anchor=west] at (14,3) {\bfseries Shift by 8};
\node[second,anchor=west] at (46,3) {\bfseries Shift by 4};
\node[navy,anchor=east] at (14,14) {Ancilla $\ket0$};
\draw[wire] (14,14)--(93,14);
\foreach \y/\j in {21/3,26/2,31/1,36/0}{
 \node[navy,anchor=east] at (14,\y) {$q_{\j}$};
 \draw[wire] (14,\y)--(99,\y);
}
\foreach \x/\y/\col in {25/21/first,62/21/second,70/26/second}{
 \draw[\col,thick] (\x,14)--(\x, \y);
 \node[dot=\col] at (\x,14) {};
 \draw[\col,thick,fill=white] (\x,\y) circle[radius=5pt];
 \draw[\col,thick] (\x,\y) ++(-5pt,0)--++(10pt,0);
 \draw[\col,thick] (\x,\y) ++(0,-5pt)--++(0,10pt);
}
\draw[second,thick] (62,22.25)--(62,26);
\node[dot=second] at (62,26) {};
\foreach \x/\col/\g in {17/first/H,32/first/H,40/navy/M,55/second/H,78/feedback/S,86/second/H,93/navy/M}
 \node[gate=\col] at (\x,14) {$\g$};
\node[gate=navy] at (48,14) {$\ket0$};
\node[navy,font=\footnotesize] at (48,18) {Reset};
\node[first] at (40,18) {$b_0$};
\node[second] at (98,14) {$b_1$};
\draw[feedback] (39.85,12)--(39.85,7.85)--(78.15,7.85)--(78.15,11.1);
\draw[feedback] (40.15,12)--(40.15,8.15)--(77.85,8.15)--(77.85,11.1);
\fill[feedback] (77.4,11)--(78.6,11)--(78,12.15)--cycle;
\node[feedback,font=\footnotesize] at (59,6.3) {Apply $S$ only if $b_0=1$};
\end{tikzpicture}
\caption{Digital circuit for reading the two least significant frequency bits
on a ring of $L=16$ sites. The first CNOT implements the entire
controlled translation $U_8$ of Eq.~\eqref{eq:binary-half-shift}.
The second round implements $U_4$ with a Toffoli gate and a CNOT.
No separate momentum coupling is required in this circuit.
Each $M$ measures the ancilla in the computational basis. The double
line carries the classical result $b_0$ to the phase gate
$S=\operatorname{diag}(1,i)$. Only the ancilla is reset.
The signal qubits run from $q_3$ (most significant) to $q_0$.}
\label{fig:shift-circuit}
\end{figure}
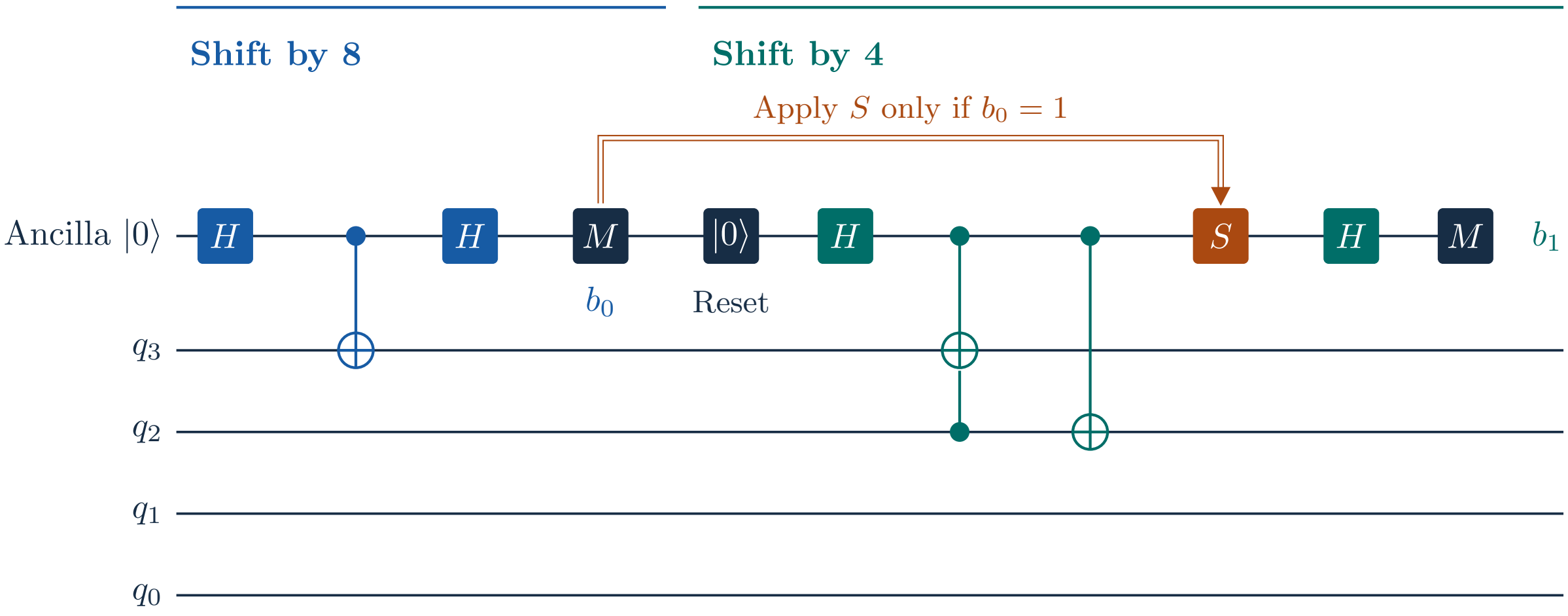

\paragraph{Two implementations of the same controlled translation.}
Figure~\ref{fig:shift-circuit} gives an exact digital implementation
for $L=16$. The four signal qubits encode the site index $j$ in binary,
with $q_3$ the most significant bit. Adding eight modulo sixteen flips
only $q_3$. For example, the shift interchanges $\ket{0011}$ and
$\ket{1011}$. With the discrete momentum of
Eq.~\eqref{eq:discrete-momentum} and unit lattice spacing, we therefore have
\begin{equation}
 S_8=e^{-i8\hat P/\hbar}=X\otimes I^{\otimes 3},\qquad
 U_8=\ket0\bra0\otimes I_{16}+\ket1\bra1\otimes S_8 .
 \label{eq:binary-half-shift}
\end{equation}
The first CNOT in Fig.~\ref{fig:shift-circuit} realizes $U_8$ with the ancilla as control
and $q_3$ as target. It permutes the site amplitudes of the existing
signal coherently, without reading or reloading the register. A direct
momentum coupling and this gate are alternative ways to implement
$U_8$. Once either has acted, the shift is complete.

In the second round the carry into $q_3$ depends on the original value
of $q_2$, so the Toffoli gate precedes the controlled flip of $q_2$.

\paragraph{How the third measurement isolates one bit.}
Continue with $L=16$ and write $k=b_0+2b_1+4b_2+8b_3$.
After the two rounds in Fig.~\ref{fig:shift-circuit}, the measurement
record gives the classical number $u_2=b_0+2b_1$. We want to read
$b_2$ while $b_3$ is still unknown. A controlled shift by $d_2=L/8=2$
gives the pointer a relative phase
\begin{equation}
 e^{-2\pi i k/8}
 =\underbrace{e^{-2\pi i u_2/8}}_{\text{known phase}}\,
  \underbrace{e^{-i\pi b_2}}_{\text{sign to be read}}\,
  \underbrace{e^{-2\pi i b_3}}_{=1}.
 \label{eq:third-bit-phase}
\end{equation}
The higher bit contributes a whole number of turns. If $b_0=b_1=1$,
then $u_2=3$. Multiplying the $\ket1$ component by $e^{3\pi i/4}$
cancels the known phase and leaves $(-1)^{b_2}$.

\paragraph{The correction gate in round \texorpdfstring{$t$}{t}.}
Number the rounds from $t=0$ to $n-1$. At the start of round $t$ the
previous outcomes determine $u_t=\sum_{\ell=0}^{t-1}2^\ell b_\ell$,
with $u_0=0$. Every mode consistent with this record has the form
\begin{equation}
 k=\underbrace{u_t}_{\text{measured bits}}
  +\underbrace{2^t b_t}_{\text{next bit}}
  +\underbrace{2^{t+1}q}_{\text{higher bits}},
 \qquad q\in\mathbb Z .
 \label{eq:bit-decomposition}
\end{equation}
Prepare the pointer in $\ket{+}$ and apply the controlled shift by
$d_t=L/2^{t+1}$. For each such mode, the relative phase factors as
\begin{equation}
 e^{-2\pi i k d_t/L}
 =e^{-2\pi i k/2^{t+1}}
 =e^{-2\pi i u_t/2^{t+1}}\,e^{-i\pi b_t}\,e^{-2\pi i q}.
 \label{eq:translation-phase}
\end{equation}
The last factor is one because $q$ is an integer. To cancel the first
factor, apply the single-qubit gate $D_t$ to the pointer after the
controlled shift and before the final Hadamard. In the ordered basis
$(\ket0,\ket1)$ its matrix and action are
\begin{equation}
 D_t=\begin{pmatrix}1&0\\0&e^{2\pi i u_t/2^{t+1}}\end{pmatrix},
 \qquad
 D_t\frac{1}{\sqrt2}\begin{pmatrix}1\\e^{-2\pi i k d_t/L}\end{pmatrix}
 =\frac{1}{\sqrt2}\begin{pmatrix}1\\(-1)^{b_t}\end{pmatrix}.
 \label{eq:feedback-gate}
\end{equation}
Only the classical record $u_t$ enters the gate. In particular,
$D_0=I$, and $D_1$ is the phase gate $S$ in Fig.~\ref{fig:shift-circuit}
when $b_0=1$. The corrected relative phase is therefore
\begin{equation}
 e^{2\pi i u_t/2^{t+1}}e^{-2\pi i k d_t/L}
 =e^{-2\pi i(k-u_t)/2^{t+1}}=(-1)^{b_t}.
 \label{eq:shiftbit}
\end{equation}
The final Hadamard converts this sign into a measurable bit,
\begin{equation}
 H\frac{\ket0+(-1)^{b_t}\ket1}{\sqrt2}=\ket{b_t}.
 \label{eq:bit-readout}
\end{equation}
After measuring the pointer, update the record by setting
$u_{t+1}=u_t+2^t b_t$.

\noindent\begin{minipage}{\linewidth}
\textbf{Example.} For the input mode $k=11=(1011)_2$, the following
table traces the four rounds. The correction column gives the factor
applied to the $\ket1$ component of the pointer.
\begin{center}
\begin{tabular}{cccccc}
\toprule
Round $t$ & Shift $d_t$ & Known $u_t$ & Correction & Sign & Outcome $b_t$\\
\midrule
0 & 8 & 0 & $1$ & $-1$ & 1\\
1 & 4 & 1 & $i$ & $-1$ & 1\\
2 & 2 & 3 & $e^{3\pi i/4}$ & $+1$ & 0\\
3 & 1 & 3 & $e^{3\pi i/8}$ & $-1$ & 1\\
\bottomrule
\end{tabular}
\end{center}
The bits arrive least significant first. The final record is
$u_4=1+2+0+8=11$.
\end{minipage}

\subsection{What one copy reveals}
\label{sec:copy}
To see how the measurement changes a superposition, consider a record
$u_t$ after $t$ rounds. Equation~\eqref{eq:shiftbit} shows that the
next readout separates the surviving modes according to their next bit.
Starting with all modes at $t=0$, the cumulative projector is therefore
\begin{equation}
 \Pi_{t,u_t}=\sum_{\substack{0\le k<L\\k\equiv u_t\pmod{2^t}}}
 \ket{\omega_k}\bra{\omega_k},\qquad
 \Pr(u_t)=\|\Pi_{t,u_t}\ket Q\|^2
 =\sum_{k\equiv u_t\pmod{2^t}}|c_k|^2 .
 \label{eq:record-projector}
\end{equation}
For example, if $L=16$ and $\ket Q=(\ket{\omega_3}+\ket{\omega_7})/\sqrt2$,
the first two outcomes are both one. The third measurement distinguishes
$3$ from $7$ with equal probabilities and leaves the corresponding mode
in the register. The last measurement gives zero in either case.

All these projectors commute with $\hat P$. In the ideal circuit, with
no intervening dynamics mixing the modes, this is a quantum
nondemolition measurement of discrete momentum. Repeating the full
measurement on the same register returns the same frequency. An exact
Fourier mode is identified with certainty in $n$ binary measurements.
For a general input the entire record is \emph{one} sample from the
power spectrum. Estimating the original spectral weights requires
fresh preparations. A tone between Fourier bins can populate several
bins even when the source contains only one oscillation.

\paragraph{Resources and relation to phase estimation.}
This readout implements iterative phase estimation~\cite{iterative}
on $S_1$, since $S_{d_t}=S_1^{d_t}$. It shares the adaptive feedback
of the semiclassical Fourier transform~\cite{griffiths}. Here the
controlled operations are modular additions on the signal register.
Each shift increments the top $t+1$ bits modulo $2^{t+1}$ when the
ancilla is one. A linear-size carry circuit with temporary workspace
therefore gives $O(n^2)$ arithmetic gates over $n$ rounds, with one
reusable measurement ancilla and $n$ phase corrections assuming ideal
rotations.

\paragraph{Relation to the iterative phase estimation of Dob\v{s}\'i\v{c}ek et al.}
The iterative readout of Dob\v{s}\'i\v{c}ek et al.~\cite{iterative}
applies to a general unitary. For their two-qubit benchmark they chose
a rotation about the $z$ axis, $U=e^{-i\alpha Z}$, where $Z$ is the
Pauli operator. The states $\ket 0$ and $\ket 1$ acquire phases
$e^{-i\alpha}$ and $e^{i\alpha}$, respectively. Their benchmark requires
no spatial displacement. In our signal measurement, momentum generates
the translation $S_d=e^{-id\hat P/\hbar}$. A Fourier mode of wave
number $q$ acquires the phase $e^{-iqd}$, with $q=2\pi k/L$ on the
discrete ring. In both cases the ancilla reads out an eigenphase while
preserving the corresponding eigenstate. For a translation, the known
displacement $d$ relates that phase to the spatial frequency.

\subsection{Continuous signals on the line and on a ring}
\label{sec:continuous}
A continuous coordinate need not have a continuous momentum spectrum.
On the line a displacement produces a periodic filter in wave number.
On a ring the allowed wave numbers are discrete, and the same filter
can separate even from odd modes exactly.

\paragraph{A conditional displacement on the line.}
Let $\psi\in L^2(\mathbb R)$ be normalized, with
\begin{equation}
 \widetilde\psi(k)=\frac{1}{\sqrt{2\pi}}
 \int_{\mathbb R}\psi(x)e^{-ikx}\,dx,\qquad
 \hat P=-i\hbar\,\frac{\partial}{\partial x}.
 \label{eq:continuous-transform}
\end{equation}
Here $k$ is a wave number and $\hbar k$ is the corresponding momentum.
We now put the displacement $d$ in the pulse area, absorbing the
factor $d$ from the pointer observable in Sec.~\ref{sec:pointer} into $g(t)$.
Assume that the only interaction during the pulse is
\begin{equation}
 H_{\rm int}(t)=g(t)\ket1\bra1\otimes\hat P,\qquad
 d=\int_0^T g(t)\,dt .
 \label{eq:continuous-pulse}
\end{equation}
The pointer state $\ket0$ leaves the signal unchanged. On the $\ket1$
branch the signal evolves under $S_d=\exp(-id\hat P/\hbar)$.

\paragraph{Why the wavefunction becomes $\psi(x-d)$.}
Substituting $\hat P=-i\hbar\,\partial_x$ gives
$S_d=\exp(-d\,\partial_x)$, since $(-i)^2=-1$. For a wavefunction
whose Taylor series about $x$ converges to $\psi(x-d)$, expanding the
exponential gives
\begin{equation}
\begin{aligned}
 (S_d\psi)(x)
 &=\left(I-d\,\partial_x+\frac{d^2}{2!}\partial_x^2
              -\frac{d^3}{3!}\partial_x^3+\cdots\right)\psi(x)\\
 &=\psi(x)-d\psi'(x)+\frac{d^2}{2!}\psi''(x)
              -\frac{d^3}{3!}\psi'''(x)+\cdots
 =\psi(x-d).
\end{aligned}
 \label{eq:taylor-shift}
\end{equation}
The minus sign has a simple interpretation. A peak initially at $x_0$
now appears at $x_0+d$, since the argument $x-d$ then equals $x_0$.

The Fourier representation gives the same result for every
square-integrable signal. Momentum acts by multiplication by $\hbar k$,
so $S_d$ multiplies the Fourier amplitude by $e^{-ikd}$. Fourier inversion in $L^2$ gives
\begin{equation}
 (S_d\psi)(x)=\frac{1}{\sqrt{2\pi}}\int_{\mathbb R}
 e^{ikx}e^{-ikd}\widetilde\psi(k)\,dk
 =\frac{1}{\sqrt{2\pi}}\int_{\mathbb R}
 e^{ik(x-d)}\widetilde\psi(k)\,dk=\psi(x-d).
 \label{eq:fourier-shift}
\end{equation}

\paragraph{From the pointer gates to the measurement operators.}
Write the joint state as a column whose upper and lower entries are
the signal amplitudes for pointer states $\ket0$ and $\ket1$.
Preparing $\ket{+}=(\ket0+\ket1)/\sqrt2$ puts the same wavefunction
in both entries. The controlled displacement changes only the lower one,
\begin{equation}
 \Psi_1(x)=U_d\Psi_0(x)
 =\frac{1}{\sqrt2}
 \begin{pmatrix}I&0\\0&S_d\end{pmatrix}
 \begin{pmatrix}\psi(x)\\\psi(x)\end{pmatrix}
 =\frac{1}{\sqrt2}\begin{pmatrix}\psi(x)\\\psi(x-d)\end{pmatrix}.
 \label{eq:pointer-displacement}
\end{equation}
Next apply a phase gate to the pointer,
\begin{equation}
 D_\phi=\begin{pmatrix}1&0\\0&e^{i\phi}\end{pmatrix},\qquad
 \Psi_2(x)=D_\phi\Psi_1(x)
 =\frac{1}{\sqrt2}\begin{pmatrix}\psi(x)\\e^{i\phi}\psi(x-d)\end{pmatrix}.
 \label{eq:pointer-phase}
\end{equation}
The final Hadamard makes the two branches interfere,
\begin{equation}
 \Psi_3(x)=H\Psi_2(x)
 =\frac12\begin{pmatrix}1&1\\1&-1\end{pmatrix}
 \begin{pmatrix}\psi(x)\\e^{i\phi}\psi(x-d)\end{pmatrix}
 =\frac12\begin{pmatrix}
 \psi(x)+e^{i\phi}\psi(x-d)\\
 \psi(x)-e^{i\phi}\psi(x-d)
 \end{pmatrix}.
 \label{eq:pointer-interference}
\end{equation}
The factor $1/2$ comes from the two factors of $1/\sqrt2$ in the
preparation and the Hadamard. Measuring the pointer selects the upper
entry for $b=0$ and the lower entry for $b=1$. The selected entry is
the unnormalized signal $(M_b\psi)(x)$. Thus the two measurement
operators (Kraus operators) are
\begin{equation}
 M_b=\frac{I+(-1)^b e^{i\phi}S_d}{2},\qquad
 (M_b\psi)(x)=\frac{\psi(x)+(-1)^b e^{i\phi}\psi(x-d)}{2}.
 \label{eq:kraus}
\end{equation}
Here $b$ labels the outcome, while $d$ and $\phi$ are experimental
settings. For an outcome of positive probability $p_b$, the normalized
signal is $M_b\psi/\sqrt{p_b}$.

\paragraph{From amplitudes to probabilities.}
By the Born rule the probability of outcome zero is the squared norm
of the upper entry,
\begin{equation}
 p_0(d,\phi)=\|M_0\psi\|^2
 =\frac14\int_{\mathbb R}|\psi(x)+e^{i\phi}\psi(x-d)|^2\,dx .
 \label{eq:born-zero}
\end{equation}
To see how each wave number contributes, use the translation phase
derived above. The Fourier amplitude of the sum is
\begin{equation}
 \widetilde{M_0\psi}(k)
 =\tfrac12\big[\widetilde\psi(k)+e^{i\phi}e^{-ikd}\widetilde\psi(k)\big]
 =\tfrac12\big[1+e^{-i(kd-\phi)}\big]\widetilde\psi(k).
 \label{eq:filtered-amplitude}
\end{equation}
Parseval's identity preserves the squared norm, giving
\begin{equation}
 p_0(d,\phi)=\frac14\int_{\mathbb R}
 |1+e^{-i(kd-\phi)}|^2\,|\widetilde\psi(k)|^2\,dk .
 \label{eq:parseval-zero}
\end{equation}
Set $\theta=kd-\phi$. The sum and difference of the two amplitudes
give complementary weights,
\begin{equation}
\begin{aligned}
 |1+e^{-i\theta}|^2
 &=(1+e^{-i\theta})(1+e^{i\theta})
 =2+2\cos\theta=4\cos^2(\theta/2),\\
 |1-e^{-i\theta}|^2
 &=(1-e^{-i\theta})(1-e^{i\theta})
 =2-2\cos\theta=4\sin^2(\theta/2).
\end{aligned}
 \label{eq:filter-identities}
\end{equation}
The factor four cancels the prefactor $1/4$ in each probability. Hence
\begin{align}
 p_0(d,\phi)&=\int_{\mathbb R}|\widetilde\psi(k)|^2
                   \cos^2\!\left(\frac{kd-\phi}{2}\right)dk,\label{eq:filter-zero}\\
 p_1(d,\phi)&=\int_{\mathbb R}|\widetilde\psi(k)|^2
                   \sin^2\!\left(\frac{kd-\phi}{2}\right)dk .\label{eq:filter-one}
\end{align}
Their sum is one because the two weights add to one at every $k$.

\paragraph{Tuning the filter.}
For $d\ne0$, the first filter transmits fully when $kd-\phi=2\pi j$
and vanishes when $kd-\phi=(2j+1)\pi$, with $j\in\mathbb Z$.
Changing $d$ sets the peak spacing $2\pi/|d|$. At fixed $d$, increasing
$\phi$ by $\Delta\phi$ shifts every peak by $\Delta\phi/d$.
The observed fraction of zeros estimates the total spectral power
weighted by this filter. The Fourier transform enters the analysis
only. The apparatus implements the displacement, phase gate, Hadamard
and pointer measurement.

Subtracting the two probabilities connects the measurement to the
autocorrelation introduced in Sec.~\ref{sec:corr},
\begin{equation}
 p_0-p_1=\int_{\mathbb R}|\widetilde\psi(k)|^2\cos(kd-\phi)\,dk
 =\operatorname{Re}\!\left[e^{i\phi}\langle\psi|S_d|\psi\rangle\right].
 \label{eq:correlation-quadrature}
\end{equation}
Choosing $\phi=0$ and $\phi=-\pi/2$ on separate preparations gives the
real and imaginary parts of the autocorrelation at displacement $d$.

For a packet concentrated near $\bar{k}$ with rms width $\sigma_k$ and
$|d|\sigma_k\ll1$, we obtain $p_0\simeq\cos^2[(\bar{k}d-\phi)/2]$.
The expression is exact for an ideal plane wave understood as a
generalized eigenstate. At fixed nonzero $d$, wave numbers separated by
$2\pi/|d|$ have identical responses for every $\phi$. Varying $d$ helps
resolve this ambiguity. Each $M_b$ commutes with momentum, but conditioning
on $b$ reweights the spectrum of a packet by the corresponding filter
and subsequent normalization. The two filters generally overlap, so a
single outcome on the line does not determine a binary digit of $k$.

\subsubsection{Estimating a single frequency by doubling the displacement}
\label{sec:unwrap}
Let $k$ denote the fixed but unknown spatial frequency (wave number)
of a single mode. We know only that $0\le k<K$. For the ideal plane
wave $\psi(x)=e^{ikx}$, translation by the displacement $d_j$ chosen
at stage $j$ gives
\begin{equation}
 (S_{d_j}\psi)(x)=\psi(x-d_j)=e^{ik(x-d_j)}
                 =e^{-ikd_j}\psi(x).
 \label{eq:stage-translation}
\end{equation}
The displacement sets the phase we probe. At stage $j$, we use pointer
measurements to estimate $kd_j$ modulo $2\pi$ and denote the resulting
angle by $\theta_j$. We write $\widehat{k}_j$ for our estimate of $k$
after that stage. Thus $\widehat{k}_0$ is the initial estimate and
$\widehat{k}_{j-1}$ is the estimate available at the start of stage
$j\ge1$. The procedure applies phase estimation at successively doubled
scales~\cite[Sec.~V]{kimmel} to the translation phase.

\paragraph{Measure the phase at one displacement.}
For the ideal single mode,
\begin{equation}
 p_0(d,\phi)=\cos^2\!\left(\frac{kd-\phi}{2}\right)
            =\frac{1+\cos(kd-\phi)}{2}.
 \label{eq:single-mode-response}
\end{equation}
At a fixed $d>0$, measure the pointer repeatedly at each of two phase
settings. The two probabilities give
\begin{equation}
 2p_0(d,0)-1=\cos(kd),\qquad
 2p_0(d,\pi/2)-1=\sin(kd).
 \label{eq:quadratures}
\end{equation}
Here we use $+\pi/2$ to obtain the positive sine. The setting $-\pi/2$
above gives the imaginary part of $e^{-ikd}$, which has the opposite sign.
At displacement $d_j$, let $\widehat p_0$ denote the observed fraction
of zeros at each setting. Compute
\begin{equation}
 X_j=2\widehat p_0(d_j,0)-1,\quad
 Y_j=2\widehat p_0(d_j,\pi/2)-1,\quad
 \theta_j=\operatorname{atan2}(Y_j,X_j)\bmod 2\pi .
 \label{eq:measured-angle}
\end{equation}
The two-argument arctangent uses the signs of both components to
determine the quadrant. We report the angle in $[0,2\pi)$. If both
estimates vanish, the phase is undefined and further data are needed.

\paragraph{Why a single displacement can be ambiguous.}
Both probabilities are unchanged when $kd$ increases by $2\pi$.
For example, at $d=\pi/4$ the wave numbers $3$ and $11$ give phases
$3\pi/4$ and $11\pi/4$. Their difference is one complete turn, so
even exact measurements at this displacement cannot distinguish them.
The candidate wave numbers at stage $j$ are
\begin{equation}
 k_m^{(j)}=\frac{\theta_j+2\pi m}{d_j},\qquad m\in\mathbb Z.
 \label{eq:candidate-frequencies}
\end{equation}
We use a short displacement to resolve the ambiguity and then increase
the displacement to improve precision.

\paragraph{Step 1. Choose the initial displacement.}
Choose $d_0=\pi/K$. Since $0\le k<K$, the initial phase satisfies
$0\le kd_0<\pi$. In the ideal case, $\theta_0=kd_0$ and there are no
complete turns to recover.\footnote{\label{fn:initial-noise}With measurement
noise, an angle slightly below zero is reported just below $2\pi$.
Choose the representative $\theta_0+2\pi m_0$ closest to $\pi/2$, the
midpoint of the allowed interval. Set
$m_0=\operatorname{round}((\pi/2-\theta_0)/(2\pi))$ and use
$\widehat{k}_0=(\theta_0+2\pi m_0)/d_0$.
For example, if $\theta_0=2\pi-0.02$, then $m_0=-1$ and the corrected
angle is $-0.02$ radians.}
Dividing the angle by the displacement gives
\begin{equation}
 \widehat{k}_0=\frac{\theta_0}{d_0}.
 \label{eq:initial-turn}
\end{equation}

\paragraph{Step 2. Double the displacement and count complete turns.}
At stage $j\ge1$, the frequency $k$ is unchanged while the displacement
doubles. The product $d_{j-1}\widehat{k}_{j-1}$ estimates the phase at
the previous displacement. To predict the unwrapped phase at the new
displacement, we double that prediction to obtain
$d_j\widehat{k}_{j-1}=2d_{j-1}\widehat{k}_{j-1}$.
Choose the integer number of turns that brings
the measured angle closest to that prediction,
\begin{equation}
 m_j=\operatorname{round}\!\left(
       \frac{d_j\widehat{k}_{j-1}-\theta_j}{2\pi}\right),
 \qquad
 \widehat{k}_j=\frac{\theta_j+2\pi m_j}{d_j}.
 \label{eq:unwrap-update}
\end{equation}
Equivalently, choose the candidate $k_m^{(j)}$ closest to
$\widehat{k}_{j-1}$.

\paragraph{Remark on each iteration.}
After initialization, we double the displacement to $d_j=2d_{j-1}$,
measure the angle $\theta_j$ using the two pointer settings in
Eq.~\eqref{eq:measured-angle}, and compute the new frequency estimate
$\widehat{k}_j$ using Eq.~\eqref{eq:unwrap-update}.

\paragraph{Step 3. Stop at the desired precision.}
Assume that at every stage the measured phase differs from the true
phase by at most $\epsilon<\pi/3$ radians modulo $2\pi$. The first
unwrapped phase is within $\pi/2+\epsilon<\pi$ of the midpoint, so
the midpoint rule in footnote~\ref{fn:initial-noise} selects the correct turn. If the previous estimate has error
at most $\epsilon/d_{j-1}$, doubling the displacement makes the phase
prediction error at most $2\epsilon$. The correctly unwrapped measurement
is therefore within $3\epsilon<\pi$ of the prediction. Since adjacent
representatives differ by $2\pi$, the rounding rule selects the correct
one. By induction,
\begin{equation}
 |\widehat{k}_j-k|\le\frac{\epsilon}{d_j}
 =\frac{K\epsilon}{2^j\pi}.
 \label{eq:frequency-error}
\end{equation}
For a target error $\delta>0$, stop at the first $j$ with
$d_j\ge\epsilon/\delta$. This requires
\begin{equation}
 J=\max\!\left\{0,\left\lceil\log_2
       \frac{K\epsilon}{\pi\delta}\right\rceil\right\}
 \label{eq:doubling-count}
\end{equation}
doublings, or $J+1$ stages including the initial measurement.

\begin{center}
\begin{minipage}{0.98\linewidth}
\textbf{Example with $K=16$.}
Suppose the true wave number is $11$. The angles below are illustrative
noisy readings in radians. Only the bound $K$ and the measured angles
enter the calculation.
\begin{center}
\begin{tabular}{ccccc}
\toprule
Stage $j$ & Displacement $d_j$ & Angle $\theta_j$ & Turns $m_j$ &
Estimate $\widehat{k}_j$\\
\midrule
0 & $\pi/16$ & 2.200 & 0 & 11.2045\\
1 & $\pi/8$  & 4.300 & 0 & 10.9499\\
2 & $\pi/4$  & 2.360 & 1 & 11.0048\\
3 & $\pi/2$  & 4.710 & 2 & 10.9985\\
4 & $\pi$    & 3.142 & 5 & 11.0001\\
5 & $2\pi$   & 0.001 & 11 & 11.0002\\
\bottomrule
\end{tabular}
\end{center}
At stage 2 the two candidates in $[0,16)$ are
$2.360/(\pi/4)\simeq3.0048$ and $(2.360+2\pi)/(\pi/4)\simeq11.0048$.
The previous estimate $\widehat{k}_1=10.9499$ predicts a phase of
$(\pi/4)10.9499\simeq8.60$ radians at the new displacement, twice the
previous phase of $4.30$. Hence we choose $2.360+2\pi\simeq8.643$ and
obtain $\widehat{k}_2\simeq11.0048$. At stage 5 the
measured angle is almost zero, yet the previous estimate correctly
predicts eleven complete turns.
\end{minipage}
\end{center}

The error bound halves at each stage, although the realized error
can fluctuate. Each stage requires two settings and repeated trials
to meet the assumed angular accuracy with adequate confidence. A
single incorrect turn can affect later estimates. For a finite packet,
the single-mode approximation also requires $d_J\sigma_k\ll1$.
A loss of interference contrast at large displacements can limit the
precision achievable with a fixed number of preparations.

\paragraph{Remark on the number of signal copies.}
For an exact translation eigenstate, one copy of the signal suffices
for all stages, even though estimating each probability takes many
pointer measurements. Indeed, if $S_d\ket\psi=e^{-ikd}\ket\psi$,
then for either outcome $b$ the measurement operator acts as
\begin{equation}
 M_b\ket\psi
 =\frac{1+(-1)^b e^{i(\phi-kd)}}{2}\ket\psi .
 \label{eq:eigenstate-update}
\end{equation}
For every outcome of nonzero probability, normalization leaves only
a global phase. We can therefore measure and reset the ancilla, change
$d$ or $\phi$, and couple it to the same signal again. This quantum
nondemolition procedure assumes that reading and resetting the ancilla
preserves the signal and that the mode remains stable between trials.

An exact plane wave on the line is a generalized eigenstate. The
continuous ring below provides a normalizable example. For a finite
wave packet, different wave numbers generally acquire different
weights after each outcome. Reusing one packet can progressively
localize its momentum, but the resulting record need not reproduce
the original packet's probabilities. Estimating those probabilities
or reconstructing the original spectrum generally requires fresh
preparations.

\paragraph{Remark on selecting one frequency.}
A nondemolition measurement preserves each frequency eigenstate, but
generally changes a superposition of discrete frequencies. If the
measurements distinguish the modes, they can select one of them.
For example, on a ring of circumference $\ell$, take
$\psi=(\varphi_1+\varphi_2)/\sqrt{2}$. A shift by $\ell/2$ reverses
the sign of $\varphi_1$ and leaves $\varphi_2$ unchanged. With
$\phi=0$, ancilla outcome $0$ therefore leaves the signal in $\varphi_2$,
while outcome $1$ leaves it in $\varphi_1$. Each occurs with probability
$1/2$.

\subsubsection{Exact frequency bits on a continuous ring}
Let the circumference be $\ell$ and impose periodic boundary conditions
$\psi(x+\ell)=\psi(x)$. The normalized modes and their translation phases are
\begin{equation}
 \varphi_m(x)=\ell^{-1/2}e^{2\pi imx/\ell},\qquad
 S_d\varphi_m=e^{-2\pi imd/\ell}\varphi_m,\qquad m\in\mathbb Z.
 \label{eq:ring-modes}
\end{equation}
For $d=\ell/2$ the phase is $(-1)^m$. At $\phi=0$ the two operators
$M_b=(I+(-1)^bS_{\ell/2})/2$ are now orthogonal projectors.
The coordinate remains continuous throughout this parity measurement.

More generally, after observing $u_t=m\bmod 2^t$, set
\begin{equation}
 d_t=\frac{\ell}{2^{t+1}},\qquad
 \phi_t=\frac{2\pi u_t}{2^{t+1}} .
 \label{eq:ring-feedback}
\end{equation}
The phase $e^{i\phi_t}e^{-2\pi imd_t/\ell}$ is precisely the sign in
Eq.~\eqref{eq:shiftbit} with $k$ replaced by $m$. After $n$ rounds the
record gives $m\bmod 2^n$. For example, modes $3$ and $19$ give identical
records in the first four rounds. A fifth displacement $\ell/32$ with
$\phi_4=2\pi(3)/32$ distinguishes them. A known interval of at most
$2^n$ consecutive mode indices suffices for unique identification in
$n$ rounds. Without such a restriction the measurement resolves a
residue class, and a superposition can retain several modes in that class.

\subsubsection{Interferometric implementation and nondemolition readout}
\label{sec:mzi}
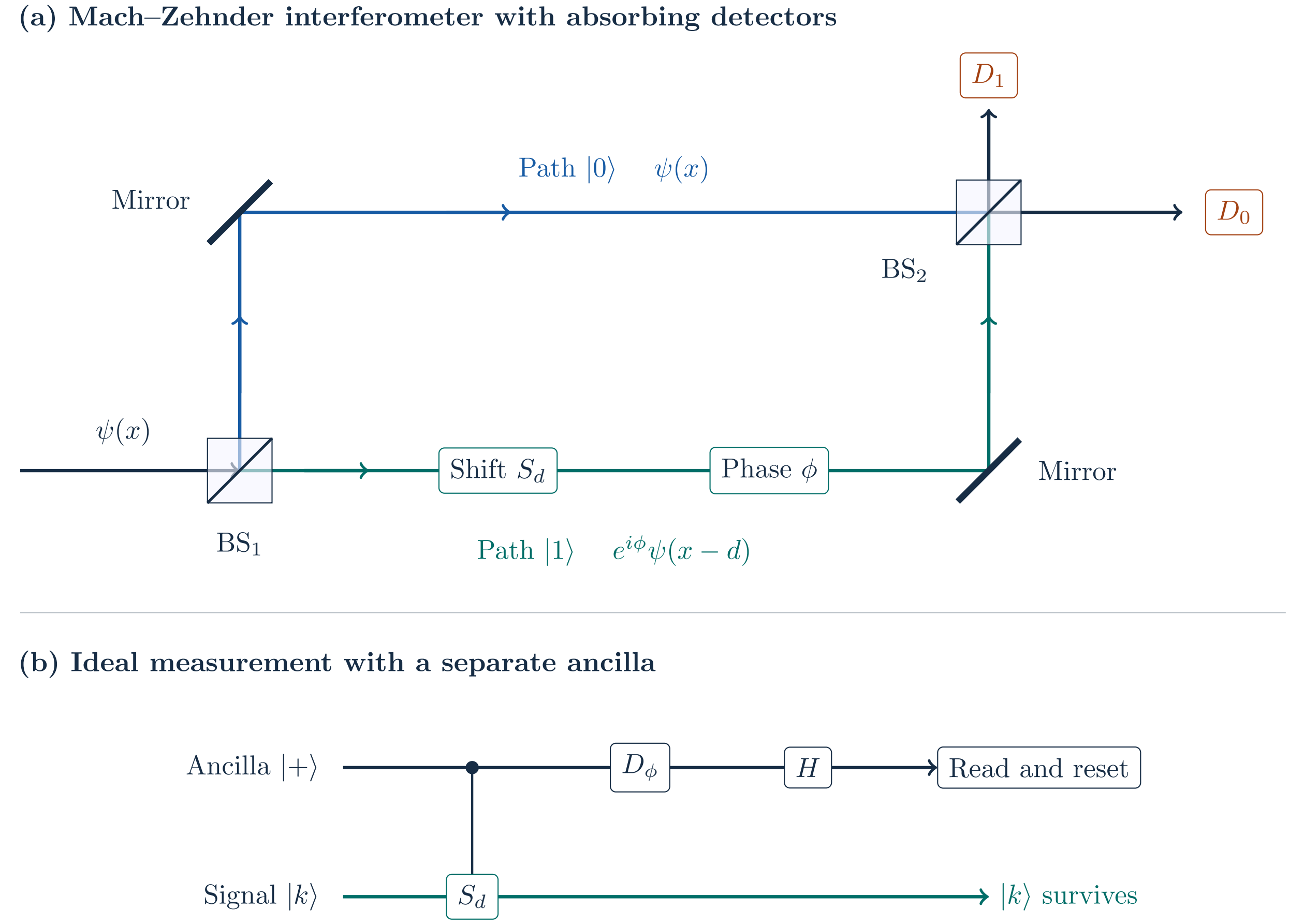
\begin{figure}[!htb]
\centering
\begin{tikzpicture}[x=.01\linewidth,y=.01\linewidth,font=\small,
 ray/.style={line width=1.2pt},block/.style={draw=navy,fill=white,
 rounded corners=2pt,inner sep=4pt},every node/.style={text=navy}]
\definecolor{navy}{HTML}{172D45}
\definecolor{upper}{HTML}{175BA4}
\definecolor{lower}{HTML}{006E68}
\definecolor{absorb}{HTML}{A34112}
\node[anchor=west,font=\small\bfseries] at (0,47) {(a) Mach--Zehnder interferometer with absorbing detectors};
\draw[ray,navy,->] (1,12)--(18,12);
\node at (9,15) {$\psi(x)$};
\draw[ray,upper] (18,12)--(18,32)--(76,32);
\draw[ray,upper,->] (18,18)--(18,24);
\draw[ray,upper,->] (34,32)--(39,32);
\node[text=upper] at (47,35.3) {Path $\ket0$ \quad $\psi(x)$};
\draw[ray,lower] (18,12)--(76,12)--(76,32);
\draw[ray,lower,->] (23,12)--(28,12);
\draw[ray,lower,->] (76,18)--(76,24);
\node[block,draw=lower] at (38,12) {Shift $S_d$};
\node[block,draw=lower] at (59,12) {Phase $\phi$};
\node[text=lower] at (47,5.8) {Path $\ket1$ \quad $e^{i\phi}\psi(x-d)$};
\foreach \x/\y in {18/32,76/12}{
 \draw[navy,line width=2.3pt] (\x,\y) ++(-2.4,-2.4)--++(4.8,4.8);}
\node[anchor=east] at (15,33) {Mirror};
\node[anchor=west] at (79,12) {Mirror};
\draw[ray,navy,->] (76,32)--(91,32);
\draw[ray,navy,->] (76,32)--(76,40);
\foreach \x/\y in {18/12,76/32}{
 \draw[navy,fill=blue!4,fill opacity=.6] (\x,\y) ++(-2.5,-2.5) rectangle ++(5,5);
 \draw[navy,line width=1pt] (\x,\y) ++(-2.5,-2.5)--++(5,5);}
\node at (18,6.3) {BS$_1$};
\node at (69.5,27.5) {BS$_2$};
\node[block,draw=absorb,text=absorb] at (95,32) {$D_0$};
\node[block,draw=absorb,text=absorb] at (76,42.6) {$D_1$};
\draw[navy!30] (1,1)--(99,1);
\node[anchor=west,font=\small\bfseries] at (0,-3) {(b) Ideal measurement with a separate ancilla};
\node[anchor=east] at (25,-11) {Ancilla $\ket{+}$};
\node[anchor=east] at (25,-21) {Signal $\ket{k}$};
\draw[ray,navy,->] (26,-11)--(72,-11);
\draw[ray,lower,->] (26,-21)--(76,-21);
\draw[navy,thick] (36,-11)--(36,-21);
\fill[navy] (36,-11) circle (2.4pt);
\node[block,draw=lower] at (36,-21) {$S_d$};
\node[block] at (49,-11) {$D_\phi$};
\node[block] at (62,-11) {$H$};
\node[block,anchor=west] at (72,-11) {Read and reset};
\node[anchor=west,text=lower] at (76,-21) {$\ket{k}$ survives};
\end{tikzpicture}
\caption{Two readouts of the controlled displacement. (a) The balanced
beam splitters BS$_1$ and BS$_2$ split and recombine the paths. A click
at $D_0$ or $D_1$ absorbs the photon. (b) Only the ancilla is measured.
An input translation eigenmode survives up to a global phase.}
\label{fig:mzi}
\end{figure}

Consider a single photon with transverse wavefunction $\psi(x)$.
In a balanced Mach--Zehnder interferometer the path of the photon
serves as the two-state pointer. Figure~\ref{fig:mzi} compares two
ways of reading this pointer. Both give the same probabilities in the
ideal model. They differ in what remains available after the measurement.

\paragraph{How the two paths implement the measurement.}
The first beam splitter prepares the path state $\ket{+}$.
In path $\ket0$ the field propagates unchanged. In path $\ket1$ a
lateral displacement shifts the transverse profile by $d$ while
preserving its direction of propagation. A phase shifter then multiplies
this branch by $e^{i\phi}$. These operations implement
Eqs.~\eqref{eq:pointer-displacement} and~\eqref{eq:pointer-phase}.
We assume matched polarizations and equal magnification in the two
arms, and absorb the fixed beam-splitter phases into the phase convention.

The second beam splitter acts as the final Hadamard. Its output fields
are the sum and difference in Eq.~\eqref{eq:pointer-interference}.
For example, when $d=\phi=0$ the two amplitudes cancel at $D_1$ and
all photons exit through port zero. For general settings, detectors
collecting the full transverse profiles give the port probabilities
in Eqs.~\eqref{eq:filter-zero} and~\eqref{eq:filter-one}.

For a temporal signal, an additional vacuum path length $\Delta L$ in
one arm introduces the delay $\tau=\Delta L/c$. With the Fourier
convention of Sec.~\ref{sec:continuous}, the phase $\omega\tau$ replaces
$kd$. For a monochromatic input the probability of a click at $D_0$
is $\cos^2[(\omega_0\tau-\phi)/2]$. Doubling the path difference
therefore implements the successive delays of Sec.~\ref{sec:unwrap}.

\newpage
\paragraph{What survives the measurement?}
\textbf{An ordinary output detector absorbs the photon that produces
the click.} The ideal beam splitters and mirrors preserve photon number.
Absorption occurs at detection, so each new trial in
Fig.~\ref{fig:mzi}(a) requires a fresh photon. The two port counts
measure the filter probabilities, but leave no photon for the next
displacement.

\textbf{The ideal ancilla protocol in Fig.~\ref{fig:mzi}(b) is a
quantum nondemolition measurement of momentum.} Only the separate
ancilla is read and reset. Since each $M_b$ is a function of $\hat P$,
it preserves every momentum eigenspace. Equation~\eqref{eq:eigenstate-update}
shows that either possible outcome leaves an exact eigenmode unchanged
up to a global phase. The same signal can therefore undergo the next
controlled displacement, provided that the readout and intervening
dynamics preserve the mode. For a superposition the outcome generally
changes the relative weights of its modes.

An optical realization of repeated measurements on a single photon
would require a nondestructive readout that also preserves the signal
mode. Reiserer, Ritter, and Rempe~\cite{reiserer} demonstrated
nondestructive detection of a photon's presence using an atom in a
cavity. Preserving the relevant momentum mode through repeated
interrogations is an additional requirement here.

\subsection{Comparison with Fourier sampling in Shor's algorithm}
\label{sec:shiftorder}
The preceding discussion concerned continuous signals. We now return to
a finite ring to compare two ways of reading a discrete Fourier label.
In Shor's algorithm, the usual Fourier transform followed by a measurement
of the exponent register requires no separate von Neumann apparatus.
The comparison concerns the distribution of the observed Fourier labels.
The pointer description applies to our readout, independently of how
the signal was prepared.

For the
frequency readout, we follow the general approach of
Dob\v{s}\'i\v{c}ek et al.~\cite{iterative} and apply single-ancilla
iterative phase estimation to the cyclic shift operator. The signal
is a state of an $n$-qubit exponent register with $L=2^n$ basis states.
We know the preparation procedure, but the spacing $r$ between successive
exponents giving the same residue is unknown.

Here $r$ is the multiplicative
order of the base $x$ modulo $N$. Modular exponentiation correlates
the exponent register with a second register that stores the residue.
The joint state is
\begin{equation}
 \ket{\Psi}=\frac{1}{\sqrt L}\sum_{a=0}^{L-1}\ket a\ket{x^a\bmod N}.
 \label{eq:modular-state}
\end{equation}
We keep every outcome. If the measured residue is
$x^{a_0}\bmod N$, the surviving exponents are precisely those congruent
to $a_0$ modulo $r$. After normalization the first register is in the state
\begin{equation}
 \ket{Q_{a_0}}=\frac{1}{\sqrt m}\sum_{j=0}^{m-1}\ket{a_0+jr},
 \qquad m=1+\left\lfloor\frac{L-1-a_0}{r}\right\rfloor ,
 \qquad 0\le a_0<r .
 \label{eq:exponent-state}
\end{equation}
Here $a_0$ is the least exponent giving the observed residue.
We apply the bit-by-bit frequency readout of Sec.~\ref{sec:bits} directly to $\ket{Q_{a_0}}$.
Figure~\ref{fig:shift-circuit} illustrates the first two rounds for
$L=16$. The circuit shifts the exponent modulo $L$.
Neither $a_0$ nor $r$ is needed to choose these shifts.

\paragraph{Relation to earlier measurements.}
The readout in Sec.~\ref{sec:unknown} specializes the single-ancilla
iterative phase estimation circuit shown in Fig.~2 of the paper by
Dob\v{s}\'i\v{c}ek et al.~\cite{iterative}. To see the correspondence, take their
unitary to be the cyclic shift $U=S_1$ on the exponent register.
In round $t$ the controlled power is
\begin{equation}
 U^{2^{n-1-t}}=S_{L/2^{t+1}},\qquad
 U\ket{\omega_k}=e^{-2\pi i k/L}\ket{\omega_k}.
 \label{eq:shift-powers}
\end{equation}
Thus the two controlled operations in Fig.~\ref{fig:shift-circuit}
are $U^8$ and $U^4$ for $L=16$. The correction $D_t$ cancels the
phase from the bits already measured. Its positive sign follows from
the negative exponent in our translation convention. This is the
feedback rule of iterative phase estimation applied to the Fourier
eigenmodes of the shift identified by Kitaev~\cite{kitaev}.

Griffiths and Niu~\cite{griffiths} showed how classical feedback can
implement the final Fourier measurement in Shor's algorithm. Here we
obtain the same outcome statistics by coupling an ancilla to successive
translations. The distinction between the two registers matters.
Modular multiplication prepares the periodic state, while the phase
measurement acts on the exponent register. Its eigenphase gives a
frequency index $k$ from which we must still infer the order $r$.

\paragraph{One frequency sample and the fundamental frequency.}
A periodic signal can contain several harmonics. A single readout can
select a higher harmonic, so the observed frequency alone need not
identify the fundamental. When the observation window contains only
part of the last period, the measured Fourier bin may lie near a
harmonic rather than exactly at it. The nondemolition readout preserves
the selected Fourier mode. Once the measurement has resolved that mode,
repeating it on the same copy returns the same frequency index and
provides no independent sample of the original spectrum.

\subsubsection{Recovering the order}
Since $\langle\omega_k|a\rangle=L^{-1/2}e^{-2\pi i ka/L}$, taking
the overlap of Eq.~\eqref{eq:exponent-state} with the Fourier mode
$\ket{\omega_k}$ gives
\begin{equation}
\begin{aligned}
 \langle\omega_k|Q_{a_0}\rangle
 &=\frac{1}{\sqrt{mL}}\sum_{j=0}^{m-1}
 e^{-2\pi i k(a_0+jr)/L}\\
 &=\frac{e^{-2\pi i ka_0/L}}{\sqrt{mL}}
 \sum_{j=0}^{m-1}e^{-2\pi i kjr/L}.
\end{aligned}
 \label{eq:exponent-overlap}
\end{equation}
Taking the squared modulus removes the phase $e^{-2\pi i ka_0/L}$
and gives Shor's Fourier sampling distribution~\cite{shor,shorjournal} conditional
on the measured residue,
\begin{equation}
 \Pr(k\mid a_0)=|\langle\omega_k|Q_{a_0}\rangle|^2
 =\frac{1}{mL}\left|\sum_{j=0}^{m-1}e^{-2\pi i kjr/L}\right|^2 .
 \label{eq:shiftorder}
\end{equation}
Shor derives the joint probability of the frequency and the residue
in Eqs.~(5.5)--(5.7) of the preprint version of Ref.~\cite{shorjournal}.
The observed residue occurs for $m$ of the $L$ exponents, so dividing
that joint probability by $m/L$ gives Eq.~\eqref{eq:shiftorder}.
The number of terms $m$ can still depend on the offset $a_0$.
If $r\mid L$, the distribution is uniform on
$k=sL/r$ for $s=0,\ldots,r-1$. Otherwise the geometric sum has peaks
near these values. The circuit still reads the discrete index $k$
exactly, while $k/L$ only approximates a fraction $s/r$.

In the usual choice $N^2\le L<2N^2$, a sample at the nearest integer
to $sL/r$ satisfies
\begin{equation}
 \left|\frac{k}{L}-\frac{s}{r}\right|
 \le\frac{1}{2L}<\frac{1}{2r^2}.
 \label{eq:convergent-bound}
\end{equation}
Thus the reduced fraction occurs among the continued-fraction convergents
of $k/L$. Its denominator is $r/\gcd(s,r)$. One tests candidate
denominators $d$ by computing $x^d\bmod N$ and repeats the experiment
as needed. A return to one certifies a multiple of the order.

\paragraph{Example with modulus 15.}
For $x=2$ and $N=15$, the order is four, so the small illustrative
window $L=16$ happens to contain four complete periods. Outcome $1$ in
the residue register gives
$\ket{Q_0}=(\ket 0+\ket 4+\ket 8+\ket{12})/2$.
Shifts by eight and four preserve this state, fixing the first two
bits at zero. The next two bits are each conditionally fair. The table
follows one possible record, with bits listed in measurement order.
\begin{center}
\begin{tabular}{cccc}
\toprule
Shift & Ancilla phase factor & Measured bit & Surviving frequencies\\
\midrule
$8$ & $1$ & $b_0=0$ & $0,4,8,12$\\
$4$ & $1$ & $b_1=0$ & $0,4,8,12$\\
$2$ & $1$ & $b_2=1$ & $4,12$\\
$1$ & $i$ & $b_3=1$ & $12$\\
\bottomrule
\end{tabular}
\end{center}
The record gives $k=4+8=12$, hence $k/L=3/4$. The denominator gives
$r=4$ and the two factors are $\gcd(2^2-1,15)=3$ and $\gcd(2^2+1,15)=5$.
The other residue outcomes yield the same frequency distribution.
In particular, keeping every residue removes the return penalty,
although a sample such as $k=0$ gives no information about the order.

Modular exponentiation and classical recovery remain part
of Shor's algorithm. The construction changes how the Fourier sample
is measured and gives no asymptotic speedup over Shor's method.

\section{Recovering two frequencies by Prony's method}
\label{sec:prony}
A full run of the measurement in Sec.~\ref{sec:unknown} selects one Fourier
mode. Can we instead infer both frequencies from the average pointer
readings at just two displacements? For two distinct modes on a ring,
Prony's method~\cite{potts} gives a direct reconstruction.

\paragraph{Measuring two complex correlations.}
Let the signal on $N$ sites be
\begin{equation}
 \ket Q=A_1\ket{\omega_{k_1}}+A_2\ket{\omega_{k_2}},\qquad
 w_\ell=|A_\ell|^2>0,\qquad w_1+w_2=1 .
 \label{eq:two-modes}
\end{equation}
Write $z_\ell=e^{-2\pi i k_\ell/N}$ for the eigenvalue of a one-site
shift. Since the two Fourier modes are orthogonal, the cross terms
vanish and the autocorrelation is a sum of two exponentials,
\begin{equation}
 C(d)=\bra Q S_d\ket Q=w_1z_1^d+w_2z_2^d .
 \label{eq:cyclic-moments}
\end{equation}
For each $d=1,2$, the von Neumann coupling of Sec.~\ref{sec:pointer} prepares
\begin{equation}
 \ket{\Psi_d}=\frac{\ket0\ket Q+\ket1 S_d\ket Q}{\sqrt2},\qquad
 \langle X\otimes I\rangle_{\Psi_d}=\operatorname{Re}C(d),\quad
 \langle Y\otimes I\rangle_{\Psi_d}=\operatorname{Im}C(d).
 \label{eq:cyclic-readout}
\end{equation}
Thus we measure only the ancilla. The shifts are cyclic, so every site
contributes and no position window is needed.

\paragraph{Recovering the two modes.}
Form the polynomial whose roots are the unknown translation eigenvalues,
\begin{equation}
 (z-z_1)(z-z_2)=z^2-c_1z-c_0,\qquad
 c_1=z_1+z_2,\quad c_0=-z_1z_2 .
 \label{eq:prony-polynomial}
\end{equation}
Each root satisfies $z_\ell^{d+2}=c_1z_\ell^{d+1}+c_0z_\ell^d$.
Multiplying by $w_\ell$ and summing gives the same recurrence for $C(d)$.
Since $C(0)=1$ and $C(-1)=\overline{C(1)}$, the cases $d=-1,0$ give
\begin{equation}
 C(1)=c_1+c_0\overline{C(1)},\qquad C(2)=c_1 C(1)+c_0 .
 \label{eq:cyclic-recurrence}
\end{equation}
Eliminating $c_1$ from the second equation yields
\begin{equation}
 c_0=\frac{C(2)-C(1)^2}{1-|C(1)|^2},\qquad
 c_1=C(1)-c_0\overline{C(1)} .
 \label{eq:cyclic-coefficients}
\end{equation}
The denominator equals $w_1w_2|z_1-z_2|^2>0$. Solving the quadratic
in Eq.~\eqref{eq:prony-polynomial} and taking the arguments gives
\begin{equation}
 k_\ell=-\frac{N}{2\pi}\arg z_\ell\pmod N,\qquad \ell=1,2 .
 \label{eq:cyclic-frequencies}
\end{equation}

\paragraph{Example.}
On a ring of $N=16$ sites, suppose the exact readings give
$C(1)=(-1-i)/2$ and $C(2)=0$. Equation~\eqref{eq:cyclic-coefficients}
gives $c_0=-i$ and $c_1=-1-i$. The polynomial factors as
$z^2+(1+i)z+i=(z+i)(z+1)$, so the two frequency indices are $4$ and $8$.

\paragraph{Measurement cost.}
The four settings ($X$ and $Y$ at each of two shifts) yield four
expectation values. Estimating them requires repeated trials on fresh
copies because an earlier outcome can change the relative mode weights.
When the modes are close or one is weak, the small denominator in
Eq.~\eqref{eq:cyclic-coefficients} can amplify estimation errors.

\section{Conclusion}
The von Neumann measurement coupling lets us use controlled translations
to measure correlations, filter signals, and identify frequencies.
For frequency identification, the pointer records the phase acquired
under translation, allowing a quantum nondemolition measurement that
preserves each Fourier eigenstate up to a global phase (Secs.~\ref{sec:corr} and~\ref{sec:pointer}).

Projecting the translated signal onto a reference state gives the
autocorrelation when the reference is the original signal.
Reflecting the signal before translation and choosing the conjugate
reference gives the circular convolution. The probability of successful
postselection then measures the overlap of the two power spectra (Secs.~\ref{sec:corr} and~\ref{sec:conv}).

We also constructed complementary low-pass and high-pass filters
by interfering the unshifted and one-site-shifted branches of the
signal. A single controlled
translation creates both branches from one input. After a Hadamard
on the pointer, outcome $0$ selects the local average $(I+S_1)/2$,
which preserves the constant mode. Outcome $1$ selects the local
difference $(I-S_1)/2$, which removes that mode and favors rapid
variations. Their power responses are $\cos^2(q/2)$ and $\sin^2(q/2)$,
respectively. Averaging several consecutive shifts gives a moving
average, while repeated low-pass outcomes give binomial weights.
In each case the selected signal remains available for further processing
without a Fourier transform. The probability of obtaining it depends
on how much of the input spectrum the filter transmits (Sec.~\ref{sec:filters}).

For a single Fourier mode on a ring of $2^n$ sites, measuring and
resetting the pointer $n$ times identifies the mode and preserves it
for further use. For a superposition the same procedure selects one
mode. This distinction sets the limit on what can be learned from
one copy (Secs.~\ref{sec:bits}--\ref{sec:copy}).

The boundary conditions and the physical readout both matter. A half
turn on a continuous ring measures mode parity exactly. On the line,
a displacement gives a periodic response in wave number. An optical
interferometer with absorbing detectors can reproduce the pointer
statistics, whereas repeated interrogation of the same signal requires
a readout that preserves the measured mode (Secs.~\ref{sec:continuous} and~\ref{sec:mzi}).

In order finding, the observable measured directly is the Fourier
mode of the exponent register. The multiplicative order enters through
the spacing of the exponents and hence through the distribution of
measurement records. Keeping every residue avoids waiting for a
particular return. Inferring the order can still require classical
reconstruction and independent runs (Sec.~\ref{sec:shiftorder}).

Finally, Prony's method uses the complex autocorrelations at two shifts
to recover both frequencies of a two-mode signal in exact arithmetic. The precision of the
reconstruction depends on the separation and weights of the modes (Sec.~\ref{sec:prony}).

\end{document}